\documentclass{article}

\usepackage[english]{babel}

\usepackage[a4paper,top=2cm,bottom=2cm,left=3cm,right=3cm,marginparwidth=1.75cm]{geometry}

\usepackage{amsmath}
\usepackage{amssymb}
\usepackage{subcaption}
\usepackage{graphicx}
\usepackage{tabularx}
\usepackage[colorlinks=true, allcolors=blue]{hyperref}
\usepackage{abstract}
\usepackage{authblk}
\usepackage[capitalise,nameinlink]{cleveref}

\title{Which is better? An analytical comparison of Ridge and Lasso Regularization for simple model systems with Gaussian noise}

\author[a]{\normalsize Mirko Fischer}
\author[a]{Andreas Heuer}

\affil[a]{Institute of Physical Chemistry, University of Münster, Corrensstraße 28/30, 48149 Münster, Germany}
\date{}

\begin{document}

\renewcommand{\sectionautorefname}{section}
\renewcommand{\subsectionautorefname}{section}
\renewcommand{\subsubsectionautorefname}{section}

\def\varx{\sigma_x^2}
\def\vare{\sigma_\eta^2}
\def\epseffr{\epsilon_\mathrm{eff}^\mathrm{Ridge}}
\def\epseffl{\epsilon_\mathrm{eff}^\mathrm{Lasso}}

\def\denr{(M\sigma_x^2 +\lambda)}
\def\denrc{(M\sigma_x^2+\lambda)}
\def\ms{(M\sigma_x^2+\lambda)}

\def\den{M\sigma_x^2}
\def\densq{M^2\sigma_x^4}
\def\densqm{M\sigma_x^4} 
\def\densqs{M^2\sigma_x^2}
\def\densqms{M\sigma_x^2} 

\def\epsa{\langle\epsilon\rangle}
\def\epsb{\langle\epsilon^2\rangle}
\def\dif{\mathop{}\!\mathrm{d}}
\def\epseff{\epsilon_\mathrm{eff}}

\def\fa{\frac{\lambda}{\varx}}
\def\fc{\frac{1}{M\varx}}

\def\denRidge{\ms}
\def\Ridgeden{\left( M\sigma_x^2 +\lambda \right)^2 k_{20}(\lambda)}
\def\Ridgedenn{\left( M\sigma_x^2 +\lambda \right)^2 k_{21}(\lambda)}

\maketitle

\begin{abstract}
In this paper, we present an analytical comparison of Ridge and Lasso regularization for simple linear regression models with one or two parameters. Explicit expressions for the expected mean squared test error (MSE) are derived and analyzed. Random effects arising from observation noise and the selection of training data are accounted for, enabling a systematic comparison of the two regularization methods. A systematic expansion in fluctuations of the training features allows us to investigate models with very small training sets. The framework enables the determination of optimal regularization parameters that minimize the expected test error and maximize the improvement compared to unregularized linear regression. The analytical predictions show good agreement with numerical simulations performed using scikit-learn.

We find that Ridge regularization generally outperforms Lasso in the single-parameter setting. In contrast, already in the two-parameter case, the situation becomes more intricate: the relative performance of Ridge and Lasso depends strongly on the magnitudes of the true parameters relative to their noise-induced uncertainties. Specifically, Lasso is particularly advantageous when one parameter is small on this scale while the other is large. Ridge is generally preferable when both parameters are small or both are large. Finally, we show that the theoretical framework can be generalized to models with more fitting parameters within the quadratic-fluctuation approximation.
\end{abstract}

\section{Introduction}

During the past years machine learning (ML) models have gained significant importance not only in every-day-life but also in the scientific community.  
For example, AlphaFold \cite{jumper2021, varadi2024} has revolutionized the prediction of protein folding, machine learning interatomic potentials have been used to simulate large atomistic systems with quantum chemical accuracy at low computational cost \cite{drautz2019, batzner2022, batatia2022} and generative models have been used to discover new molecules with enhanced properties for various applications \cite{oliveira2022, gebauer2022inverse}.

The effective application of ML models to these and other scientific questions requires not only an in-depth understanding of the models itself but also of emerging phenomena. 

All ML models are fitted to data. This fitting process is also called training. Typically the training data comprises some input for the models (features) and some output (objectives), which should be predicted by the model based on the given input.
To access the quality of a model, typically an error metric is evaluated for already known data (training data and error) and for unseen data (test data and error). The error metric compares the predictions of a model to the corresponding ground truth. During the training process a so-called cost function is minimized by adjusting the parameters of the model based on the provided training data. The cost function typically comprises one or more error metrics and additional terms, which we will discuss below.

One of the most common emerging phenomena is called overfitting. 
It describes the process of training a model to that point where it captures not only the underlying important patterns, but also noise and irrelevant patterns. As a result, the model loses its generalization ability, which can be recognized by an increasing test error.
Typically, the risk of overfitting increases with model complexity. Therefore, it is very likely to occur in highly parameterized models with hundreds, thousands, or even millions of parameters, while the amount of available training data is comparatively small. In extreme cases of over-parameterized models, the number of parameters significantly exceeds the amount of training data.

Several ideas and methods have been developed to overcome this issue. Some ML models allow the training process to be stopped at exactly that point when the test error starts to increase. Other models allow the adjustment of the number of parameters. In the early days of machine learning, e.g. the best subset selection method played an important role. In this method models with different subsets of parameters are compared. Based on the observed impact of individual parameters on the test error, parameters with a low impact are set to zero \cite{hocking1967selection, hastie2017extended}.
However, the ever-increasing complexity of ML models requires more intelligent methods, such as regularization methods, which are discussed in this article.

The first ideas for regularization were developed already in the 1970s. They are based on a very simple concept: A penalty term is added to the cost function, which penalizes high parameter values.

For a regression problem in machine learning, we define the mean square error (MSE) as a general cost function:
\begin{equation}
    C(\hat{b}) = \frac{1}{2M}\sum_{i}^{M} (z_i - \hat{z}_i)^2. 
\end{equation}
Here, $z_i$ is the ground truth objective and $\hat{z}_i$ is the corresponding prediction of a model with parameters $\hat{b}$. The optimal parameters are obtained by minimizing $C(\hat{b})$ w.r.t $\hat{b}$.

When applying regularization, the cost function is modified by an additional additive term $\lambda |b|^n$, so that

\begin{equation}
    C(\hat{b}) = \frac{1}{2M}\sum_{i}^{M} (z_i - \hat{z}_i)^2 + \lambda |b|^n,
    \label{eq:cost_function}
\end{equation}

where $n=1$ corresponds to Lasso (least absolute shrinkage and selection operator) and $n=2$ corresponds to Ridge regularization, which are the most common used exponents. $\lambda>0$ is the so-called regularization parameter, which controls the regularization strength.

Ridge regularization (sometimes also called Tikhonov regularization) was proposed in 1970 by Hoerl and Arthur \cite{hoerl1970Ridge, hoerl1970Ridge2}. A few years later, Lasso was proposed by Tibshrani \cite{tibshirani1996}. Newer ideas also aim to combine both regularization types in the elastic net approach \cite{zou2005regularization}.

Both regularization methods and their different variations have been already discussed, analysed and compared in detail in literature, providing analytical understanding and efficient computational implementations \cite{tibshirani2013Lasso}. However, the discussion is often either very generic for an arbitrary number of parameters \cite{hastie.2020, saleh2019theory} from which it is hard to compare both approaches directly, or limited to very specific applications \cite{melkumova2017comparing, ogutu2012genomic, garcia2021prediction, fonti2017feature}.

Among the here cited literature, numerous other examples can be easily found. There is broad consensus that Ridge regularization is useful, when there are many non-zero parameters of approximately the same order of magnitude. In contrast, Lasso regularization is in particular useful when some parameters are negligible small or strictly zero, whereas other parameters are much larger. Specifically, Lasso regularization provides a sparse solution of fit parameters. \cite{ tibshirani1996, Chernozhukov.2017, Wang.2020}

In contrast to other literature, we aim to understand the underlying fundamentals of Lasso and Ridge regularization from very simple model systems (with only one or two fitting parameters) for linear regression. Therefore, we derive exact equations for expected test errors (MSE). This enables a direct and transparent analytical comparison of both methods across different choices of the true model parameters. Therefore, we expect the proposed approach to be of considerable practical relevance.
To our knowledge, such an analysis and comparison of regularization methods has not yet been carried out in the existing literature, although there are approaches to estimate at least the MSE for a given regression problem in both approaches. \cite{Chernozhukov.2017, van2015lecture, bayati2011Lasso, bayati2013estimating, alrashdi2020precise}. 
Many existing analytical approaches focus on
high-dimensional or asymptotic regimes.
In contrast, we explicitly investigate models
with very few training observations and derive
analytical expressions that account for
fluctuations of the training features.

This paper is structured as follows: First, we provide a brief overview over existing literature, followed by the derivation of expressions for the expected test errors. Subsequently, the main ideas and effects of both methods are discussed. Initially, we focus on the derivation for a very simple model that includes only one single fitting parameter for Ridge regularization, followed by the more complicated Lasso regularization. Next, we extend the developed formalism to more complex models and present an analogous derivation of the expected test errors for two-parameter models, which already show the complexity of models with even more parameters.
The analytical expressions are compared to numerical simulations performed with the scikit-learn \cite{ Scikit-Learn} package. Finally, we directly compare Lasso and Ridge regularization and provide practical guidance on the appropriate choice of method.

\section{Related Work}
\label{sec:related_work}

The properties of Ridge and Lasso regularization have been studied extensively,
including their expected estimation and prediction errors, the selection of
regularization parameters, and the influence of the training data.
Here, we briefly review analytical results and comparisons that are
particularly relevant to the present study.

For Ridge regularization, the fitted coefficients depend linearly on the
observed responses. This permits an analytical average over the observation
noise for fixed training features
\cite{van2015lecture,mcdonald2009ridge}.
When the training features are random, the prediction error also depends on
the distribution of their empirical covariance matrix.
Random-design effects have been investigated, for example, through
finite-sample prediction-error bounds by Mourtada and Rosasco
\cite{mourtada2022randomdesign}.
Further work addresses weighted Ridge regularization and prediction in
overparameterized models \cite{Wu.2020,Tsigler.2023}.

For Lasso regularization, the analysis is more involved because fitted
coefficients may become exactly zero, depending on the data.
A particularly simple case arises for orthogonal training features.
For two feature vectors $\boldsymbol{x}$ and $\boldsymbol{y}$,
orthogonality means
$\boldsymbol{x}\cdot\boldsymbol{y}=\sum_{i=1}^{M}x_i y_i=0$
in the actual training sample, rather than only on average.
In this case, the Lasso problem separates into scalar soft-thresholding
problems, whose Gaussian mean squared errors have been studied in the
context of wavelet shrinkage \cite{donohoJohnstone1994}.

Of particular relevance is the work of Chernozhukov, Hansen, and Liao
\cite{Chernozhukov.2017}.
They derived explicit finite-sample expressions for the expected squared
estimation errors of scalar Ridge and Lasso estimators in the Gaussian
sequence model and extended these expressions additively to an arbitrary
number of parameters.
The Gaussian sequence model includes regression with a suitably normalized
orthogonal design as a special case.
They also derived the optimal Ridge regularization parameter and compared
both methods at their respective risk-minimizing regularization strengths
for a model containing large and small coefficients.
Thus, explicit scalar error expressions, their extension to orthogonal
designs, and comparisons based on optimal regularization parameters
are already available in the literature.

Exact finite-sample analyses are not restricted to orthogonal designs.
Ewald and Schneider \cite{EwaldSchneider2020} derived distributional
results for the Lasso estimator with general fixed design matrices,
including nonorthogonal features, and examined the associated
coefficient-selection patterns.
Their results describe the estimator distribution without assuming a
large number of observations.
Such a distribution can, in principle, also be used to calculate the
corresponding mean squared estimation error.

Other work addresses complementary statistical properties of Lasso,
including prediction consistency and persistence
\cite{greenshtein2004persistence,greenshtein2006best},
error guarantees for sparse estimation
\cite{vanGeer2008,bunea2007sparsity}, and conditions for identifying
nonzero coefficients \cite{zhao2006model}.
Related bounds are available for the Dantzig selector
\cite{candes2007dantzig}.
Results on the degrees of freedom of Lasso and related estimators provide
a basis for estimating prediction errors using Stein's unbiased risk
estimate (SURE) \cite{zou2007degrees,Tibshirani.2012}.

A further major direction is the analysis of regularization in
high-dimensional random-design models.
Bayati and Montanari \cite{bayati2011Lasso} characterized the asymptotic
Lasso mean squared error for Gaussian design matrices as the numbers of
observations and parameters increase together.
Bayati \textit{et al.}~\cite{bayati2013estimating} developed related
data-driven estimates of the error and noise level using approximate
message passing and SURE.
Further asymptotic characterizations were obtained by Stojnic
\cite{stojnic7291framework}.
Thrampoulidis \textit{et al.}~\cite{thrampoulidis2018precise}
considered a broader class of convex regularized estimators,
including objectives of the form
\begin{equation}
 C(\hat{\boldsymbol b})
 =\frac{1}{2M}\sum_{i=1}^{M}(z_i-\hat z_i)^2
 +\lambda f(\hat{\boldsymbol b}),
 \label{eq:cost_function_general}
\end{equation}
where $f$ is a convex penalty function; Ridge and Lasso correspond
to squared $\ell_2$ and $\ell_1$ penalties, respectively.
Related analyses include uncertainty in the design matrix and
correlated Gaussian features
\cite{alrashdi2017precise,alrashdi2020precise}.
Huang \cite{Huang2022dependence} derived the asymptotic Lasso error
for Gaussian random designs with a general population covariance
matrix, thus explicitly allowing dependence between the features.
Comparisons with numerical simulations show that such asymptotic
approaches can also yield accurate predictions at finite dimensions.
Miolane and Montanari \cite{miolane2021distribution} additionally
provided distributional results and nonasymptotic control for Lasso
under Gaussian-design assumptions.

Direct comparisons between Ridge and Lasso have also been performed
using a combination of theoretical arguments and numerical studies.
Wang \textit{et al.}~\cite{wang.2013} investigated the relative
performance of both methods as a function of noise, correlations,
and other characteristics of the data.
An extensive empirical comparison of regularization methods was
performed by Wang \textit{et al.}~\cite{Wang.2020}, who systematically
investigated the influence of sample size, dimensionality, sparsity,
signal strength, and multicollinearity on prediction and variable
selection.

From a theoretical perspective, Hansen \cite{hansen2016risk}
compared the risk bounds of James--Stein and Lasso estimators for
orthogonal designs.
The comparison of these bounds suggests that multiplicative shrinkage
is advantageous when the true coefficients are either all small
or all large relative to the noise-induced uncertainties,
whereas Lasso can be advantageous when large and small coefficients
coexist.

The existing literature thus includes exact scalar error expressions,
finite-sample distributional results for nonorthogonal fixed designs,
random-design error bounds, and high-dimensional asymptotic
predictions, as well as direct comparisons of Ridge and Lasso.
Less attention has been paid to explicit asymptotic expressions
for the improvement achieved by both methods at their respective
optimal regularization strengths as the magnitudes of the true
coefficients are varied, and to the role of finite-training-set
fluctuations in this comparison.

Our work complements the existing literature by providing an explicit
analytical framework for comparing Ridge and Lasso regularization.
Starting from Gaussian observation-noise averages at fixed training
inputs, we systematically account for finite-training-set effects
through a quadratic expansion in the fluctuations of the empirical
feature inner products, including the coupling between different
features.
We develop this framework in detail for one- and two-parameter models
and show how it can be generalized to an arbitrary number of
parameters within the quadratic-fluctuation approximation. 
On this basis, we compare both methods at their respective optimal
regularization strengths for different choices of the true model
parameters.
Particular attention is paid to the derivation and interpretation
of asymptotic expressions for the improvement achieved by both
methods and to the influence of training-feature fluctuations
on these expressions.
The analytical predictions are compared with numerical simulations
for different training-set sizes.

\section{Theoretical calculations for single-parameter models}

In the following, we derive analytical expressions for the expected MSE of the test set in Ridge and Lasso regularization. Within the expressions that depend on the regularization parameter $\lambda$, we average over random effects such as data point selection and noise.

We first introduce the model and derive a general expression for the test error, which is independent of the regularization method. Subsequently, we determine the estimators for Ridge and Lasso regularization and calculate the corresponding test errors.

Note that in this paper, all scalars are written in normal font whereas vectors are written in bold font. For clarity and simplicity, only function dependencies on $\lambda$ are stated explicitly. Dependencies on other variables are generally omitted to keep the notation concise.

\subsection{Model and general test error}

To understand the effects of regularization on the
expected test error, we introduce a simple linear
model with a single parameter $b>0$ and additive
Gaussian noise $\eta_i$:
\begin{equation}
    z_i=bx_i+\eta_i.
    \label{eq:data_model}
\end{equation}
Here, $x_i$ denotes a training feature with second
moment $\sigma_x^2=\langle x_i^2\rangle$.
The noise variables $\eta_i$ are independent of
each other and of the features, with zero mean
and variance $\sigma_\eta^2$.

The data are fitted using a linear regression
model with a single parameter $\hat{b}$:
\begin{equation}
    \hat{z}_i=\hat{b}x_i.
    \label{eq:fit_model}
\end{equation}

We consider a total of $N$ data points, of which
$M$ are used for training and $N-M$ for testing.
The expected test error, defined as the mean
squared error (MSE) on independent test data, is
\begin{equation}
    E_\mathrm{test}(\lambda)=
    \frac{1}{N-M}
    \left\langle
    \sum_{i=1}^{N-M}
    \left(\tilde{z}_i-\hat{b}(\lambda)
    \tilde{x}_i\right)^2
    \right\rangle,
    \label{eq:test_error_general}
\end{equation}
where the tilde denotes test data and the
brackets indicate averaging over all
realizations of the training and test data.
The dependence of the fitted parameter on the
regularization strength $\lambda$ is made explicit.

Using the data-generating model
$\tilde{z}_i=b\tilde{x}_i+\tilde{\eta}_i$,
the prediction error becomes
\begin{equation}
    \tilde{z}_i-\hat{b}(\lambda)\tilde{x}_i
    =(b-\hat{b}(\lambda))\tilde{x}_i
    +\tilde{\eta}_i.
\end{equation}

Since the test data are independent of the
training data and the noise has zero mean,
the cross term vanishes upon averaging.
Consequently,
\begin{equation}
    E_\mathrm{test}(\lambda)
    =\sigma_\eta^2+
    \sigma_x^2\left\langle
    (b-\hat{b}(\lambda))^2
    \right\rangle.
    \label{eq:test_error_parameter}
\end{equation}

The first term represents the irreducible
error caused by noise, whereas the second
quantifies the additional error arising
from an imperfect parameter estimate.
This expression applies to both Ridge and
Lasso regularization, whose estimators
are derived in the following sections.

\subsection{Ridge regularization}

\subsubsection{Calculation of the estimate}

For Ridge regularization, we consider the following
cost function for the single-parameter model:
\begin{equation}
    C(\hat{b})
    =\sum_{i=1}^{M}(z_i-\hat{b}x_i)^2
    +\lambda\hat{b}^2.
\end{equation}
The factor $1/(2M)$ used in the general cost
function is omitted to agree with the convention
implemented in scikit-learn for Ridge regularization.
For Lasso, this factor will be retained.
These different normalizations only affect the
definition of the regularization parameter $\lambda$.

Minimizing the cost function with respect to
$\hat{b}$ gives
\begin{equation}
\begin{aligned}
    \frac{dC(\hat{b})}{d\hat{b}}
    &=2\sum_{i=1}^{M}
    \left(-x_i z_i+\hat{b}x_i^2\right)
    +2\lambda\hat{b}\\
    &=-2\boldsymbol{x}\cdot\boldsymbol{z}
    +2\hat{b}\boldsymbol{x}\cdot\boldsymbol{x}
    +2\lambda\hat{b}.
\end{aligned}
\end{equation}
Here, we use the scalar product notation
$\boldsymbol{x}\cdot\boldsymbol{z}
=\sum_i x_i z_i$.
Setting the derivative to zero yields
\begin{equation}
    \hat{b}(\lambda)
    =\frac{\boldsymbol{x}\cdot\boldsymbol{z}}
    {\boldsymbol{x}\cdot\boldsymbol{x}+\lambda}.
    \label{eq:b_Ridge_general}
\end{equation}

For convenience, we introduce
\begin{equation}
    q=\boldsymbol{x}\cdot\boldsymbol{x}
    =\sum_{i=1}^{M}x_i^2.
\end{equation}
Inserting the data-generating model
from Eq.~\eqref{eq:data_model} gives
\begin{equation}
\begin{aligned}
    \hat{b}(\lambda)
    &=b-\frac{b\lambda}{q+\lambda}
    +\frac{\boldsymbol{x}\cdot\boldsymbol{\eta}}
    {q+\lambda}\\
    &=\frac{q}{q+\lambda}\hat{b}(0),
\end{aligned}
\label{eq:b_Ridge_model}
\end{equation}
where $\hat{b}(0)=b+
\boldsymbol{x}\cdot\boldsymbol{\eta}/q$
is the unregularized estimate.

Thus, Ridge regularization scales the
unregularized estimate by a multiplicative
factor smaller than one. It therefore shrinks
the estimate towards zero without changing
its sign. In the absence of noise, this implies
$\hat{b}(\lambda)\leq b$, whereas noise can also
lead to $\hat{b}(\lambda)>b$ in individual
realizations.

\subsubsection{Calculation of the test error}

Inserting the Ridge estimator from
Eq.~\eqref{eq:b_Ridge_model} into the
general expression for the test error,
Eq.~\eqref{eq:test_error_parameter}, yields
\begin{equation}
    E_\mathrm{test}(\lambda)
    =\sigma_\eta^2+\sigma_x^2
    \left\langle
    \frac{(b\lambda-
    \boldsymbol{x}\cdot\boldsymbol{\eta})^2}
    {(q+\lambda)^2}
    \right\rangle_{\eta,q},
\end{equation}
where $\left\langle ... \right \rangle_{\eta,q}$ denotes the averages over $\eta$ and $q$.

We first average over the training noise
for fixed training features, which are related to $q$. Since the noise
variables are independent, with zero mean
and variance $\sigma_\eta^2$, we obtain
\begin{equation}
\begin{aligned}
    \left\langle
    (\boldsymbol{x}\cdot\boldsymbol{\eta})^2
    \right\rangle_\eta
    &=\sum_{i,j=1}^{M}
    x_i x_j\langle\eta_i\eta_j\rangle_\eta\\
    &=\sigma_\eta^2\sum_{i=1}^{M}x_i^2
    =\sigma_\eta^2q.
\end{aligned}
\end{equation}
Furthermore,
$\langle\boldsymbol{x}\cdot
\boldsymbol{\eta}\rangle_\eta=0$,
so that the cross term vanishes.
Consequently,
\begin{equation}
    E_\mathrm{test}(\lambda)
    =\sigma_\eta^2+\sigma_x^2
    \left\langle
    \frac{b^2\lambda^2+\sigma_\eta^2q}
    {(q+\lambda)^2}
    \right\rangle_q.
    \label{eq:e_test_Ridge}
\end{equation}
Here, $\langle\cdots\rangle_q$ denotes
the remaining average over the distribution
of $q$.

The two contributions within the average
represent the squared bias and the variance
of the estimator for fixed $q$, respectively. \cite{Hastie.2009a}
Increasing $\lambda$ reduces the variance
but increases the squared bias. Their
competition determines the optimal
regularization strength.

\subsubsection{Optimal regularization parameter}
\label{sec:optimal_lambda_1d_ridge}

To determine the optimal regularization
parameter, we first differentiate the
test error for fixed $q$:
\begin{equation}
    \frac{\partial E_\mathrm{test}(\lambda\mid q)}
    {\partial\lambda}
    =\frac{2\sigma_x^2q}{(q+\lambda)^3}
    (\lambda b^2-\sigma_\eta^2).
\end{equation}
Setting the derivative to zero yields
\begin{equation}
    \lambda_\mathrm{opt}
    =\frac{\sigma_\eta^2}{b^2}.
\end{equation}
Since this result is independent of $q$,
it also minimizes the test error averaged
over all realizations of the training data.

Inserting $\lambda_\mathrm{opt}$ into
Eq.~\eqref{eq:e_test_Ridge} gives
\begin{equation}
\begin{aligned}
    E_\mathrm{test}(\lambda_\mathrm{opt})
    &=\sigma_\eta^2+
    \sigma_x^2\sigma_\eta^2
    \left\langle
    \frac{1}{q+\lambda_\mathrm{opt}}
    \right\rangle_q
    &<E_\mathrm{test}(0).
\end{aligned}
\end{equation}
Thus, Ridge regularization always improves
the expected test error in the presence
of noise, provided the unregularized
test error is finite.

The remaining average over $q$ can be
evaluated numerically. For Latin hypercube
sampling (LHS), it can also be reduced to
one-dimensional integrals, as shown in
Appendix~\ref{app:k_calculation_Ridge}.
In Section~\ref{sec:fluctuation_1d},
we develop an analytical approximation
that accounts for the fluctuations of $q$
using only its mean and variance.
\subsection{Lasso regularization}

\subsubsection{Calculation of the estimate}

For Lasso regularization, the cost function for the
single-parameter model is given by
\begin{equation}
    C(\hat{b})
    =\frac{1}{2M}\sum_{i=1}^{M}
    (z_i-\hat{b}x_i)^2+\lambda|\hat{b}|.
    \label{eq:cost_funct_Lasso_plus}
\end{equation}
In contrast to Ridge regularization, the factor
$1/(2M)$ is retained to agree with the convention
implemented in scikit-learn. For convenience,
we introduce $L=M\lambda$.

As for Ridge regularization, we determine the
estimate $\hat{b}$ by minimizing the cost function.
However, due to the absolute value $|\hat{b}|$,
the derivative depends on the sign of $\hat{b}$.
For $\hat{b}>0$, we obtain
\begin{equation}
    \frac{dC(\hat{b})}{d\hat{b}}
    =\frac{1}{M}\sum_{i=1}^{M}
    \left(-x_i z_i+\hat{b}x_i^2\right)
    +\lambda.
\end{equation}
Setting the derivative to zero yields
$\hat{b}=(\boldsymbol{x}\cdot\boldsymbol{z}-L)/q$,
where $q=\boldsymbol{x}\cdot\boldsymbol{x}$.
For $\hat{b}<0$, the sign of the penalty term
changes, giving
$\hat{b}=(\boldsymbol{x}\cdot\boldsymbol{z}+L)/q$.
Finally, $\hat{b}=0$ is obtained when
$|\boldsymbol{x}\cdot\boldsymbol{z}|\leq L$.

To account for the data generation and noise,
we insert Eq.~\eqref{eq:data_model} and introduce
the random variable
\begin{equation}
    \epsilon=-\boldsymbol{x}\cdot\boldsymbol{\eta}.
\end{equation}
For fixed training features, $\epsilon$ is
Gaussian distributed with zero mean and variance
$s^2(q)=\sigma_\eta^2q$.

Combining the three possible cases, we obtain
\begin{equation}
    \hat{b}(\lambda)=
    \begin{cases}
    \dfrac{bq-L-\epsilon}{q},
    & \epsilon<bq-L,\\[6pt]
    0,
    & bq-L\leq\epsilon\leq bq+L,\\[6pt]
    \dfrac{bq+L-\epsilon}{q},
    & \epsilon>bq+L.
    \end{cases}
    \label{eq:b_Lasso_cases}
\end{equation}

Alternatively, the three cases can be combined
into the compact expression
\begin{equation}
    \hat{b}(\lambda)
    =\operatorname{sgn}(\hat{b}(0))
    \max\left(
    |\hat{b}(0)|-\frac{L}{q},0
    \right),
    \label{eq:b_Lasso_soft}
\end{equation}
where $\hat{b}(0)=b-\epsilon/q$ is the
unregularized estimate.

Thus, in contrast to Ridge regularization,
Lasso reduces the absolute value of the
unregularized estimate by an additive term
$L/q$, setting it exactly to zero if its
magnitude falls below this threshold.
This is commonly referred to as soft thresholding.

In the absence of noise, and recalling that
$b>0$, the result simplifies to
$\hat{b}(\lambda)=\max(0,b-L/q)$.
For large $M$, the threshold can be approximated
by $L/q\approx\lambda/\sigma_x^2$.

For the calculation of probabilities and test
errors in the following sections, we introduce
the dimensionless thresholds
\begin{equation}
    u_\pm=\frac{bq\mp L}{s(q)}
    =\frac{bq\mp L}{\sigma_\eta\sqrt q}.
\end{equation}

\subsubsection{Probabilities for the sign of the estimate}

Due to the presence of noise, the estimated parameter
$\hat{b}$ can be positive, negative, or exactly zero.
We denote the corresponding probabilities by
$p_+(\lambda)$, $p_-(\lambda)$, and $p_0(\lambda)$,
respectively.

We use the cumulative standard normal distribution
\begin{equation}
    \Phi(u)=\frac{1}{\sqrt{2\pi}}
    \int_{-\infty}^{u}e^{-v^2/2}\,dv
    =\frac12\left[
    1+\operatorname{erf}\left(\frac{u}{\sqrt2}\right)
    \right].
\end{equation}

For fixed $q$, the Gaussian noise variable
$\epsilon$ has standard deviation
$s(q)=\sigma_\eta\sqrt q$.
According to Eq.~\eqref{eq:b_Lasso_cases},
a positive estimate requires $\epsilon<bq-L$.
Using the dimensionless threshold $u_+$
defined in the preceding section and averaging
over $q$, we obtain
\begin{equation}
    p_+(\lambda)
    =\left\langle\Phi(u_+)\right\rangle_q.
    \label{eq:p_plus}
\end{equation}

Similarly, a negative estimate requires
$\epsilon>bq+L$, giving
\begin{equation}
    p_-(\lambda)
    =\left\langle1-\Phi(u_-)\right\rangle_q.
    \label{eq:p_minus}
\end{equation}

Finally, the probability of a zero estimate is
\begin{equation}
\begin{aligned}
    p_0(\lambda)
    &=1-p_+(\lambda)-p_-(\lambda)\\
    &=\left\langle
    \Phi(u_-)-\Phi(u_+)
    \right\rangle_q.
\end{aligned}
\label{eq:p_zero}
\end{equation}

For $\lambda=0$, we obtain $p_0=0$ and
$p_++p_-=1$. With increasing $\lambda$,
$p_+$ and $p_-$ decrease, whereas $p_0$
increases. In the limit $\lambda\to\infty$,
we find $p_+\to0$, $p_-\to0$, and $p_0\to1$.

The remaining averages over $q$ account for
the fluctuations of the training features.

\subsubsection{Calculation of the test error}
\label{sec:test_error_1d_ridge}

To calculate the expected test error for Lasso
regularization, we use the general expression
derived in Eq.~\eqref{eq:test_error_parameter}.
According to Eq.~\eqref{eq:b_Lasso_cases},
the parameter error depends on the sign of
the estimate:
\begin{equation}
    b-\hat{b}(\lambda)=
    \begin{cases}
    \dfrac{\epsilon+L}{q},
    & \epsilon<bq-L,\\[6pt]
    b,
    & bq-L\leq\epsilon\leq bq+L,\\[6pt]
    \dfrac{\epsilon-L}{q},
    & \epsilon>bq+L,
    \end{cases}
\end{equation}
where $L=M\lambda$ was introduced in
Section 3.3.1.

For fixed $q$, the noise variable $\epsilon$
is Gaussian distributed with zero mean and
standard deviation $s(q)=\sigma_\eta\sqrt q$.
We introduce the standard normal probability
density
\begin{equation}
    \phi(u)=\frac{1}{\sqrt{2\pi}}e^{-u^2/2}
\end{equation}
and the truncated Gaussian moments
\begin{equation}
\begin{aligned}
    J_m^+(q,L)
    &=\int_{-\infty}^{bq-L}
      \epsilon^m
      \frac{\phi(\epsilon/s(q))}{s(q)}
      \,d\epsilon,\\
    J_m^-(q,L)
    &=\int_{bq+L}^{\infty}
      \epsilon^m
      \frac{\phi(\epsilon/s(q))}{s(q)}
      \,d\epsilon.
\end{aligned}
\label{eq:Lasso_J_def}
\end{equation}

Only the moments with $m=0,1,2$ are needed.
Using the dimensionless thresholds $u_\pm$
defined in Section 3.3.1, we obtain
\begin{equation}
\begin{aligned}
    J_0^+ &= \Phi(u_+),&
    J_0^- &= 1-\Phi(u_-),\\
    J_1^+ &= -s(q)\phi(u_+),&
    J_1^- &= s(q)\phi(u_-),\\
    J_2^+ &= s^2(q)
      \left[\Phi(u_+)-u_+\phi(u_+)\right],&
    J_2^- &= s^2(q)
      \left[1-\Phi(u_-)+u_-\phi(u_-)\right].
\end{aligned}
\label{eq:Lasso_J_results}
\end{equation}
The derivation is given in
Appendix~\ref{app_calc_epsilon}.

We now average the squared parameter error
over the Gaussian noise for fixed $q$.
For a positive estimate, the contribution
is obtained by expanding $(\epsilon+L)^2 / q^2$,
giving
$(J_2^++2LJ_1^++L^2J_0^+)/q^2$.
Similarly, the contribution from a negative
estimate is
$(J_2^--2LJ_1^-+L^2J_0^-)/q^2$.
When the estimate is zero, the squared
parameter error equals $b^2$, with
probability $1-J_0^+-J_0^-$.

Combining these three contributions, we
define the noise-averaged squared parameter
error for fixed $q$:
\begin{equation}
\begin{aligned}
R(b,q,L)={}&b^2(1-J_0^+-J_0^-)\\
&+\frac{J_2^++2LJ_1^++L^2J_0^+}{q^2}\\
&+\frac{J_2^--2LJ_1^-+L^2J_0^-}{q^2}.
\end{aligned}
\label{eq:Lasso_fixed_q_R}
\end{equation}
Here, the moments $J_m^\pm$ are evaluated
at $q$ and $L$.

The total expected test error follows by
averaging over the distribution of the
training features:
\begin{equation}
    E_\mathrm{test}(\lambda)
    =\sigma_\eta^2+\sigma_x^2
    \left\langle R(b,q,M\lambda)\right\rangle_q.
    \label{eq:Lasso_exact_R}
\end{equation}
This expression is exact for arbitrary
finite $M$. The Gaussian noise average
has been performed analytically, leaving
only the average over $q$.

For $\lambda=0$, Lasso and Ridge coincide
with unregularized linear regression,
yielding
\begin{equation}
    E_\mathrm{test}(0)
    =\sigma_\eta^2+
    \sigma_x^2\sigma_\eta^2
    \left\langle\frac{1}{q}\right\rangle_q.
\end{equation}
In the opposite limit, $\lambda\to\infty$,
the estimate becomes zero with probability
one, so that
\begin{equation}
    \lim_{\lambda\to\infty}
    E_\mathrm{test}(\lambda)
    =\sigma_\eta^2+b^2\sigma_x^2.
\end{equation}

The optimal regularization parameter is
determined in the following section.

\subsubsection{Optimal regularization parameter}

As for Ridge regularization, the optimal
regularization parameter is determined by
minimizing the expected test error.
For Lasso regularization, this leads to
\begin{equation}
    \lambda_\mathrm{opt}
    =\frac{1}{M}
    \frac{
    \left\langle
    \dfrac{s(q)}{q^2}
    \left[\phi(u_+)+\phi(u_-)\right]
    \right\rangle_q
    }{
    \left\langle
    \dfrac{1}{q^2}
    \left[\Phi(u_+)+1-\Phi(u_-)\right]
    \right\rangle_q
    }.
    \label{eq:lambda_opt_Lasso}
\end{equation}
The derivation is given in
Appendix~\ref{app:Lasso_optimality}.

In contrast to Ridge regularization,
this is an implicit equation, since the
thresholds $u_\pm=(bq\mp M\lambda_\mathrm{opt})/s(q)$
depend on $\lambda_\mathrm{opt}$ itself.
Furthermore, the averages over $q$ must be
evaluated before solving the equation.
Thus, determining the optimal regularization
parameter generally requires numerical
evaluation of the feature averages and
solution of a one-dimensional equation.
The global minimum is identified by comparing
the corresponding test errors.

An important consequence follows by considering
the derivative of the test error at $\lambda=0$.
In this case, $u_+=u_-=b\sqrt q/\sigma_\eta$,
and the derivative derived in
Appendix~\ref{app:Lasso_optimality} simplifies to
\begin{equation}
\left.
\frac{dE_\mathrm{test}}{d\lambda}
\right|_{\lambda=0^+}
=-4M\sigma_x^2\sigma_\eta
\left\langle
q^{-3/2}
\phi\left(\frac{b\sqrt q}{\sigma_\eta}\right)
\right\rangle_q<0.
\label{eq:Lasso_derivative_zero}
\end{equation}
Thus, for any finite $b$ and nonzero Gaussian
noise, sufficiently weak Lasso regularization
always reduces the expected test error,
provided the required averages are finite.
This result is exact for arbitrary finite $M$.

In contrast to Ridge regularization, the
remaining averages over $q$ cannot be reduced
in the same straightforward way to explicitly
evaluable one-dimensional integrals.
Their exact evaluation generally requires
numerical averaging over the training-feature
distribution. This provides an additional
motivation for the analytical fluctuation
approximation developed in
Section~\ref{sec:fluctuation_1d}.

\subsection{Comparison of Ridge and Lasso for a single parameter}
\label{sec:comparison_1d}

Having derived the exact test errors and optimal
regularization parameters for Ridge and Lasso,
we now compare the improvement achieved by
both methods. We define
\begin{equation}
    I=E_\mathrm{test}(0)
    -E_\mathrm{test}(\lambda_\mathrm{opt}).
    \label{eq:improvement_1d}
\end{equation}
Since both methods have the same unregularized
test error, the method with the larger improvement
also yields the smaller optimal test error.

For Ridge regularization, the exact result
$\lambda_\mathrm{opt}^\mathrm{R}=\sigma_\eta^2/b^2$
gives
\begin{equation}
    I_\mathrm{R}
    =\sigma_x^2\sigma_\eta^2
    \left\langle
    \frac{1}{q}
    -\frac{1}{q+\sigma_\eta^2/b^2}
    \right\rangle_q.
    \label{eq:Ridge_improvement_1d}
\end{equation}
For Lasso, the optimal regularization parameter
is determined by the implicit equation
\eqref{eq:lambda_opt_Lasso}.

We first consider the limit $b\to0$.
For Ridge, the optimal regularization parameter
diverges, giving
\begin{equation}
    \lim_{b\to0}I_\mathrm{R}
    =\sigma_x^2\sigma_\eta^2
    \left\langle\frac{1}{q}\right\rangle_q.
\end{equation}
For Lasso, the irreducible noise variance provides
a lower bound on the optimal test error, whereas
the zero estimator gives an upper bound:
\begin{equation}
    \sigma_\eta^2
    \leq E_\mathrm{test}^\mathrm{L}
    (\lambda_\mathrm{opt}^\mathrm{L})
    \leq \sigma_\eta^2+b^2\sigma_x^2.
\end{equation}
Both bounds approach $\sigma_\eta^2$ as $b\to0$.
Consequently,
\begin{equation}
    \lim_{b\to0}I_\mathrm{L}
    =\lim_{b\to0}I_\mathrm{R}
    =\sigma_x^2\sigma_\eta^2
    \left\langle\frac{1}{q}\right\rangle_q.
    \label{eq:improvement_small_b_1d}
\end{equation}
Thus, both methods become equally effective
when the true parameter approaches zero,
since both can suppress the fitted coefficient.

The situation differs for large $b$.
Expanding Eq.~\eqref{eq:Ridge_improvement_1d}
gives
\begin{equation}
    I_\mathrm{R}
    \simeq
    \frac{\sigma_x^2\sigma_\eta^4}{b^2}
    \left\langle\frac{1}{q^2}\right\rangle_q.
    \label{eq:improvement_large_b_Ridge}
\end{equation}
Thus, the Ridge improvement decreases
algebraically as $b^{-2}$.

For Lasso, the optimal regularization parameter
also approaches zero for large $b$.
Expanding the test error to quadratic order
around $\lambda=0$ yields
$I_\mathrm{L}\simeq
[E'_\mathrm{test}(0)]^2/
[2E''_\mathrm{test}(0)]$.
Using Eq.~\eqref{eq:Lasso_derivative_zero},
we obtain
\begin{equation}
    I_\mathrm{L}
    \simeq
    \frac{4\sigma_x^2\sigma_\eta^2}
    {\langle q^{-2}\rangle_q}
    \left[
    \left\langle
    q^{-3/2}
    \phi\left(\frac{b\sqrt{q}}{\sigma_\eta}\right)
    \right\rangle_q
    \right]^2.
    \label{eq:improvement_large_b_Lasso}
\end{equation}
For the LHS scheme considered here,
$q$ has a strictly positive lower bound
for $M\geq3$. Consequently, the Lasso
improvement is exponentially suppressed
with increasing $b^2$, in contrast to
the algebraic decay obtained for Ridge.
The derivation is given in
Appendix~\ref{app:Lasso_large_b}.

This difference reflects the distinct
regularization mechanisms. Ridge reduces
the estimate multiplicatively, whereas
Lasso applies an additive threshold and
may set the estimate exactly to zero.
For large $b$, the latter mechanism
offers little benefit because the true
parameter is clearly nonzero, while
the threshold introduces additional bias.

For intermediate values of $b$, the exact
test-error expressions can be evaluated
numerically. The relevant scale is the
noise-induced uncertainty of the
unregularized estimate,
$\sigma_\eta/\sqrt q$, for fixed $q$.

In the next section, we develop an analytical
approximation that accounts for fluctuations
of $q$ and can subsequently be extended
to two-parameter models.

\subsection{Quadratic-fluctuation approximation for single-parameter models}
\label{sec:fluctuation_1d}

\subsubsection{General approach and optimal regularization}

The exact test errors derived for Ridge and Lasso
regularization share the form
\begin{equation}
 E_{\mathrm{test}}(\lambda)
 =\sigma_\eta^2+\sigma_x^2
 \left\langle F(q,\lambda)\right\rangle_q,
 \label{eq:fluct1d_exact}
\end{equation}
where $F(q,\lambda)$ denotes the squared parameter
error after averaging over the Gaussian training
noise for fixed $q=\sum_{i=1}^M x_i^2$.

For Ridge regularization, the remaining average
can be evaluated using the exact integral
representation derived in
Appendix~\ref{app:k_calculation_Ridge}.
For Lasso, such a straightforward reduction
is not available. We therefore develop an
analytical approximation that depends only
on the mean and variance of $q$ and can
also be extended to models with multiple
fitting parameters.

For this purpose, we introduce
\begin{equation}
 Q=\langle q\rangle_q=M\sigma_x^2,\qquad
 V_q=\langle(q-Q)^2\rangle_q.
 \label{eq:fluct1d_moments}
\end{equation}
Both quantities are known analytically for random
sampling (RS) and Latin hypercube sampling (LHS);
their expressions are given in
Appendix~\ref{app:ridge2d_sampling}.

Writing $q=Q+\delta q$ and Taylor expanding
$F(q,\lambda)$ at fixed $\lambda$ gives
\begin{equation}
 F(q,\lambda)=F(Q,\lambda)
 +\delta q\,F_q(Q,\lambda)
 +\frac{(\delta q)^2}{2}F_{qq}(Q,\lambda)
 +\cdots,
\end{equation}
where $F_q$ and $F_qq$ denote the first and second derivative of $F$ with respect to $q$.
Since $\langle\delta q\rangle_q=0$, the linear
term vanishes upon averaging. Thus,
\begin{equation}
 E_{\mathrm{test}}(\lambda)
 \simeq\sigma_\eta^2+\sigma_x^2
 \left[
 F(Q,\lambda)+\frac{V_q}{2}F_{qq}(Q,\lambda)
 \right].
 \label{eq:fluct1d_general}
\end{equation}
The first contribution neglects fluctuations
of the training features, whereas the second
represents their leading nonvanishing correction.

Importantly, this is an expansion in the
fluctuations of $q$, rather than directly
in $1/M$. The sampling method enters through
the corresponding moments, in particular $V_q$.
The approximation is accurate when the
fluctuations are sufficiently small compared
to the scale over which $F$ varies.
Higher central moments are neglected.

The same approximation also allows us to
determine the optimal regularization parameter.
Differentiating Eq.~\eqref{eq:fluct1d_general}
with respect to $\lambda$ gives
\begin{equation}
 F_\lambda(Q,\lambda_{\mathrm{opt}})
 +\frac{V_q}{2}
 F_{qq\lambda}(Q,\lambda_{\mathrm{opt}})
 \simeq0.
 \label{eq:fluct1d_stationary}
\end{equation}
Let $\lambda_0$ minimize the leading term,
such that $F_\lambda(Q,\lambda_0)=0$.
Expanding the stationarity condition around
$\lambda_0$ yields
\begin{equation}
 \lambda_{\mathrm{opt}}
 \simeq\lambda_0
 -\frac{V_q}{2}
 \frac{F_{qq\lambda}(Q,\lambda_0)}
 {F_{\lambda\lambda}(Q,\lambda_0)}.
 \label{eq:fluct1d_shift}
\end{equation}
This result assumes an isolated interior
minimum with $F_{\lambda\lambda}(Q,\lambda_0)>0$.
For boundary or degenerate minima, the
approximated test error must instead be
minimized directly.

Finally, using the improvement
$I=E_{\mathrm{test}}(0)
-E_{\mathrm{test}}(\lambda_{\mathrm{opt}})$
introduced in Eq.~\eqref{eq:improvement_1d},
we obtain
\begin{equation}
\begin{aligned}
 I\simeq\sigma_x^2\bigg\{
 &F(Q,0)-F(Q,\lambda_0)\\
 &+\frac{V_q}{2}
 \left[F_{qq}(Q,0)-F_{qq}(Q,\lambda_0)\right]
 \bigg\}.
\end{aligned}
\label{eq:fluct1d_improvement}
\end{equation}
Because $F_\lambda(Q,\lambda_0)=0$,
the shift of the optimal regularization
parameter contributes to the minimum
test error only at second order in
the fluctuation variance $V_q$.

\subsubsection{Ridge regularization}
\label{sec:fluctuation_1d_ridge}

For Ridge regularization, the exact test error
in Eq.~\eqref{eq:e_test_Ridge} identifies
\begin{equation}
 F_{\mathrm R}(q,\lambda)=
 \frac{b^2\lambda^2+\sigma_\eta^2q}{(q+\lambda)^2}.
\end{equation}
Its second derivative is
\begin{equation}
 (F_{\mathrm R})_{qq}(q,\lambda)=
 \frac{6b^2\lambda^2+
 2\sigma_\eta^2(q-2\lambda)}{(q+\lambda)^4}.
\end{equation}
Thus, Eq.~\eqref{eq:fluct1d_general} becomes
\begin{equation}
\begin{aligned}
 E_{\mathrm{test}}^{\mathrm R}(\lambda)
 \simeq\sigma_\eta^2+\sigma_x^2\bigg[
 &\frac{b^2\lambda^2+\sigma_\eta^2Q}
 {(Q+\lambda)^2}\\
 &+V_q\frac{3b^2\lambda^2+
 \sigma_\eta^2(Q-2\lambda)}{(Q+\lambda)^4}
 \bigg].
\end{aligned}
\label{eq:fluct1d_ridge}
\end{equation}

As shown in Section~\ref{sec:optimal_lambda_1d_ridge},
$\lambda_{\mathrm{opt}}^{\mathrm R}
=\sigma_\eta^2/b^2$
minimizes the test error for every $q$.
Therefore, the optimum remains unchanged
when fluctuations of the training features
are included. The corresponding improvement is
\begin{equation}
\begin{aligned}
 I_{\mathrm R}
 \simeq\sigma_x^2\sigma_\eta^2\bigg[
 &\frac1Q-\frac1{Q+\lambda_{\mathrm{opt}}^{\mathrm R}}\\
 &+V_q\left(
 \frac1{Q^3}
 -\frac1{(Q+\lambda_{\mathrm{opt}}^{\mathrm R})^3}
 \right)
 \bigg].
\end{aligned}
\label{eq:fluct1d_ridge_improvement}
\end{equation}
Thus, the optimal regularization parameter
is exact, whereas the magnitude of the
improvement depends on the fluctuations of $q$.

\subsubsection{Lasso regularization}
\label{sec:fluctuation_1d_lasso}

For Lasso regularization, the noise-averaged
squared parameter error $R(b,q,L)$ was
derived in Eq.~\eqref{eq:Lasso_fixed_q_R},
with $L=M\lambda$.
Applying the general fluctuation expansion
gives
\begin{equation}
 E_{\mathrm{test}}^{\mathrm L}(\lambda)
 \simeq\sigma_\eta^2+\sigma_x^2
 \left[
 R(b,Q,L)+\frac{V_q}{2}R_{qq}(b,Q,L)
 \right],
 \qquad L=M\lambda.
 \label{eq:fluct1d_lasso}
\end{equation}

In contrast to Ridge, the optimal Lasso
regularization strength generally changes
when fluctuations of $q$ are included.
Its shift and the corresponding improvement
follow from the general expressions
\eqref{eq:fluct1d_shift} and
\eqref{eq:fluct1d_improvement}, using
$F(q,\lambda)=R(b,q,M\lambda)$.

To evaluate the fluctuation correction
explicitly, we introduce the dimensionless
variables
\begin{equation}
 \alpha=\frac{b\sqrt q}{\sigma_\eta},
 \qquad
 t=\frac{L}{\sigma_\eta\sqrt q}.
\end{equation}
Using the thresholds $u_\pm=\alpha\mp t$
defined in Section 3.3.1, we write
\begin{align}
 A&=\Phi(u_+)+\Phi(-u_-),\nonumber\\
 f(\alpha,t)&=(1+t^2)A+\alpha^2(1-A)
 -(\alpha+t)\phi(u_+)
 +(\alpha-t)\phi(u_-).
 \label{eq:fluct1d_lasso_f}
\end{align}
The exact noise-averaged squared parameter
error is then
\begin{equation}
 R(b,q,L)=\frac{\sigma_\eta^2}{q}f(\alpha,t).
\end{equation}

Differentiating twice with respect to $q$
at fixed $b$ and $L$ yields
\begin{equation}
\begin{aligned}
R_{qq}(b,q,L)
=\frac{\sigma_\eta^2}{q^3}\bigg[
 &(2+6t^2)A\\
 &-t\left(\alpha^2+\frac{11}{2}\right)
 \left[\phi(u_+)+\phi(u_-)\right]\\
 &-\frac{\alpha}{2}
 (\alpha^2+t^2+4)
 \left[\phi(u_+)-\phi(u_-)\right]
 \bigg].
\end{aligned}
\label{eq:R_qq_explicit}
\end{equation}
This expression allows the quadratic
fluctuation correction to be evaluated
without numerical differentiation.
The optimal regularization parameter
can then be determined by minimizing
Eq.~\eqref{eq:fluct1d_lasso} numerically.

\section{Theoretical calculations for two-parameter models}
\label{sec:two_parameter_models}

We now extend the analysis to a linear model with
two parameters. As in the single-parameter case,
we first average analytically over the Gaussian
training noise and then account for fluctuations
of the training features using the quadratic
approximation developed in
Section~\ref{sec:fluctuation_1d}.

We consider the model
\begin{equation}
 z_i=ax_i+by_i+\eta_i.
 \label{eq:data_model_2D}
\end{equation}
The training features $x_i$ and $y_i$ are
generated independently, have zero mean,
and are assumed to have equal second moments,
$\sigma_x^2=\langle x_i^2\rangle
=\langle y_i^2\rangle$.
This choice can be achieved by suitable
scaling of the features, as is common in
machine learning \cite{pinheiro.2025}.
The noise $\eta_i$ has zero mean and variance
$\sigma_\eta^2$ and is independent of the
training features.

The estimates $\hat a$ and $\hat b$ are used
to predict
$\hat{\tilde z}_i=\hat a\tilde x_i+\hat b\tilde y_i$
for unseen inputs. Averaging over independent
test data gives
\begin{equation}
 E_{\mathrm{test}}(\lambda)=\sigma_\eta^2+
 \sigma_x^2\left\langle
 (a-\hat a(\lambda))^2+
 (b-\hat b(\lambda))^2
 \right\rangle.
 \label{eq:test_error_2D_general}
\end{equation}
This expression holds for both Ridge and
Lasso regularization. Unlike the single-parameter
case, the two estimates are generally coupled
for finite training sets. As shown below,
the possibility of suppressing a small
coefficient while retaining a large one
can make Lasso preferable.

\subsection{Ridge regularization for two parameters}

\subsubsection{Calculation of the estimates}

For the model in Eq.~\eqref{eq:data_model_2D},
the Ridge cost function is
\begin{equation}
 C(\hat a,\hat b)
 =\sum_{i=1}^{M}(z_i-\hat a x_i-\hat b y_i)^2
 +\lambda(\hat a^2+\hat b^2).
 \label{eq:ridge2d_cost}
\end{equation}
Minimizing with respect to the two estimates
yields the coupled equations
\begin{align}
 (\boldsymbol{x}\cdot\boldsymbol{x}+\lambda)\hat a
 +(\boldsymbol{x}\cdot\boldsymbol{y})\hat b
 &=\boldsymbol{x}\cdot\boldsymbol{z},
 \label{eq:ridge2d_normal_a}\\
 (\boldsymbol{x}\cdot\boldsymbol{y})\hat a
 +(\boldsymbol{y}\cdot\boldsymbol{y}+\lambda)\hat b
 &=\boldsymbol{y}\cdot\boldsymbol{z}.
 \label{eq:ridge2d_normal_b}
\end{align}

For convenience, we define
\begin{equation}
 \begin{gathered}
 q_x=\boldsymbol{x}\cdot\boldsymbol{x},
 \qquad q_y=\boldsymbol{y}\cdot\boldsymbol{y},
 \qquad h=\boldsymbol{x}\cdot\boldsymbol{y},\\
 \xi_x=\boldsymbol{x}\cdot\boldsymbol\eta,
 \qquad \xi_y=\boldsymbol{y}\cdot\boldsymbol\eta.
 \end{gathered}
 \label{eq:ridge2d_definitions}
\end{equation}
The quantity $h$ describes the coupling
between the two feature vectors. For $h=0$,
the equations decouple into two independent
single-parameter problems.

Inserting the data-generating model and
solving the coupled equations gives
\begin{align}
 \hat a-a
 &=\frac{(q_y+\lambda)(\xi_x-\lambda a)
          -h(\xi_y-\lambda b)}
 {(q_x+\lambda)(q_y+\lambda)-h^2},
 \label{eq:ridge2d_est_a}\\
 \hat b-b
 &=\frac{(q_x+\lambda)(\xi_y-\lambda b)
          -h(\xi_x-\lambda a)}
 {(q_x+\lambda)(q_y+\lambda)-h^2}.
 \label{eq:ridge2d_est_b}
\end{align}

These expressions show explicitly how
the estimated parameters depend on the
training-feature scalar products
$q_x$, $q_y$, and $h$. Their fluctuations
will be included through a quadratic
expansion below.

For this purpose, we introduce the
Gram matrix \cite{hastie.2020, Hastie.2009a, Shawe-Taylor.2004} and the parameter and noise vectors:
\begin{equation}
 G=\begin{pmatrix}q_x&h\\h&q_y\end{pmatrix},
 \qquad
  \boldsymbol\beta=\begin{pmatrix}a\\b\end{pmatrix},
  \qquad
 \hat{\boldsymbol\beta}=\begin{pmatrix}\hat a\\\hat b\end{pmatrix},
 \qquad
 \boldsymbol\xi=\begin{pmatrix}\xi_x\\\xi_y\end{pmatrix}.
 \label{eq:ridge2d_G}
\end{equation}
The coupled estimator equations can then
be written as
\begin{equation}
 (G+\lambda\mathbf I)
 (\hat{\boldsymbol\beta}-\boldsymbol\beta)
 =\boldsymbol\xi-\lambda\boldsymbol\beta.
 \label{eq:ridge2d_vector_eq}
\end{equation}

\subsubsection{Calculation of the test error}

We first average over the Gaussian training
noise for fixed training features.
Since
$\langle\boldsymbol\xi\rangle_\eta=0$ and
$\langle\boldsymbol\xi\boldsymbol\xi^\mathsf T
\rangle_\eta=\sigma_\eta^2G$, we obtain
\begin{equation}
\begin{aligned}
 E_{\mathrm{test}}(\lambda)
 =\sigma_\eta^2+\sigma_x^2\bigg\langle
 &\lambda^2\boldsymbol\beta^\mathsf T
 (G+\lambda\mathbf I)^{-2}\boldsymbol\beta\\
 &+\sigma_\eta^2\operatorname{Tr}
 \left[G(G+\lambda\mathbf I)^{-2}\right]
 \bigg\rangle_G.
\end{aligned}
\label{eq:ridge2d_exact_error}
\end{equation}
This expression is exact for arbitrary
finite $M$. The derivation is given in
Appendix~\ref{app:ridge2d_exact}.

The remaining average involves the three
quantities $q_x$, $q_y$, and $h$.
To apply the quadratic-fluctuation approach,
we write
\begin{equation}
 G=Q\mathbf I+\Delta,\qquad
 \Delta=
 \begin{pmatrix}
 \delta q_x&h\\
 h&\delta q_y
 \end{pmatrix},
 \qquad Q=M\sigma_x^2,
 \label{eq:ridge2d_QD}
\end{equation}
where $\delta q_x=q_x-Q$ and
$\delta q_y=q_y-Q$.
For statistically equivalent feature
dimensions, we define
\begin{equation}
 V_q=\langle(\delta q_x)^2\rangle
 =\langle(\delta q_y)^2\rangle,
 \qquad V_h=\langle h^2\rangle.
 \label{eq:ridge2d_variances}
\end{equation}

We now expand the exact test error
around $G=Q\mathbf I$ in powers of
the matrix fluctuations $\Delta$.
The relevant dimensionless quantities
are $\delta q_x/(Q+\lambda)$,
$\delta q_y/(Q+\lambda)$, and
$h/(Q+\lambda)$.
Their characteristic magnitude can be
expressed through the variances as
\begin{equation}
 \frac{\sqrt{V_q+V_h}}{Q+\lambda}.
\end{equation}
The quadratic expansion is expected
to be accurate when this quantity is
sufficiently small and higher-order
fluctuation contributions can be neglected.

We retain all terms through second order
in $\Delta$, treating $V_q$ and $V_h$
as given statistical properties of the
training features. No assumption about
their dependence on $M$ is required.
The expansion also retains the full
dependence on $\lambda$ and applies
to arbitrary values of $a$ and $b$.

The resulting test error is
\begin{align}
 E_{\mathrm{test}}(\lambda)\simeq{}&
 \sigma_\eta^2+
 \sigma_x^2
 \frac{(a^2+b^2)\lambda^2+2\sigma_\eta^2Q}
 {(Q+\lambda)^2}
 \nonumber\\
 &+\sigma_x^2
 \frac{V_q+V_h}{(Q+\lambda)^4}
 \left[
 3(a^2+b^2)\lambda^2+
 2\sigma_\eta^2(Q-2\lambda)
 \right].
 \label{eq:ridge2d_approx}
\end{align}
The derivation is given in
Appendix~\ref{app:ridge2d_approx}.

For the symmetric training-feature
distributions considered here, the
optimal regularization parameter
can be determined exactly, without
using the fluctuation approximation:
\begin{equation}
 \lambda_{\mathrm{opt}}^{\mathrm{Ridge}}
 =\frac{2\sigma_\eta^2}{a^2+b^2}.
 \label{eq:ridge2d_lambda_opt}
\end{equation}
The derivation is given in
Appendix~\ref{app:ridge2d_exact}.
For $a=b=0$, the minimum is attained
as $\lambda\to\infty$.

Using this exact optimal parameter
in the same quadratic-fluctuation
expansion, the improvement
$I_{\mathrm R}=E_{\mathrm{test}}(0)-
E_{\mathrm{test}}(\lambda_{\mathrm{opt}}^{\mathrm{Ridge}})$
becomes
\begin{align}
 I_{\mathrm R}\simeq
 2\sigma_x^2\sigma_\eta^2\bigg[
 &\frac1Q-
 \frac1{Q+\lambda_{\mathrm{opt}}^{\mathrm{Ridge}}}
 \nonumber\\
 &+(V_q+V_h)\left(
 \frac1{Q^3}-
 \frac1{(Q+\lambda_{\mathrm{opt}}^{\mathrm{Ridge}})^3}
 \right)
 \bigg].
 \label{eq:ridge2d_approx_improvement_main}
\end{align}

The dependence on the training-set size
enters through $Q=M\sigma_x^2$ and
through the variances $V_q$ and $V_h$,
which depend on both $M$ and the sampling
method. For the LHS scheme used here,
these variances are calculated analytically
in Appendix~\ref{app:ridge2d_sampling}.

\subsection{Lasso regularization for two parameters}
\label{sec:lasso2d}

\subsubsection{Exact estimator for fixed training features}

For the two-parameter model in
Eq.~\eqref{eq:data_model_2D}, we minimize
\begin{equation}
 C(\hat a,\hat b)=\frac{1}{2M}\sum_{i=1}^M
 (z_i-\hat a x_i-\hat b y_i)^2
 +\lambda(|\hat a|+|\hat b|).
 \label{eq:lasso2d_cost_new}
\end{equation}
In contrast to Ridge regularization,
the solution is not a linear function
of the data because either fitted
coefficient may vanish.

Using the Gram matrix $G$, the parameter
vector $\boldsymbol\beta$, and the projected
noise $\boldsymbol\xi$ introduced in
Eq.~\eqref{eq:ridge2d_G}, together with
$L=M\lambda$, the optimality condition is
\begin{equation}
 G(\hat{\boldsymbol\beta}-\boldsymbol\beta)
 =\boldsymbol\xi-L\boldsymbol s,
 \label{eq:lasso2d_kkt_new}
\end{equation}
where $s_i=\operatorname{sgn}(\hat\beta_i)$
if $\hat\beta_i\ne0$, whereas
$s_i\in[-1,1]$ for $\hat\beta_i=0$.

For positive-definite $G$, these conditions
uniquely specify the Lasso estimator.
There are nine possible combinations of
positive, negative, and zero estimates
for the two coefficients. Within each
combination, the estimator is affine
in $\boldsymbol\xi$, and the conditions
selecting that combination are linear
inequalities in $\boldsymbol\xi$.
All nine cases are given compactly in
Appendix~\ref{app:solve_equations_Lasso}.

For fixed $G$, the projected noise
is jointly Gaussian:
\begin{equation}
 \boldsymbol\xi\mid G
 \sim\mathcal N(\boldsymbol0,\sigma_\eta^2G).
 \label{eq:lasso2d_noise_cov_new}
\end{equation}
We define the exact noise-averaged
squared parameter error for fixed $G$ as
\begin{equation}
 \mathcal R(a,b,G,L)=
 \left\langle
 (\hat a-a)^2+(\hat b-b)^2
 \right\rangle_{\boldsymbol\xi\mid G}.
 \label{eq:lasso2d_cond_risk_new}
\end{equation}
The exact ensemble-averaged test error
is then
\begin{equation}
 E_{\mathrm{test}}^{\mathrm L}(\lambda)
 =\sigma_\eta^2+\sigma_x^2
 \left\langle
 \mathcal R(a,b,G,M\lambda)
 \right\rangle_G.
 \label{eq:lasso2d_exact_risk_new}
\end{equation}

For general $G$, evaluating the conditional
risk involves integration over a bivariate
Gaussian distribution, followed by the
average over the training features.
To avoid these numerical integrations,
we develop an analytical approximation
by expanding around the mean
training-feature matrix.

\subsubsection{Quadratic expansion in the training-feature fluctuations}

We use the decomposition
$G=Q\mathbf I+\Delta$ introduced in
Eq.~\eqref{eq:ridge2d_QD}, together with
the variances $V_q$ and $V_h$ defined
in Eq.~\eqref{eq:ridge2d_variances}.
For independently generated, symmetric
feature dimensions, all mixed second
moments of $\delta q_x$, $\delta q_y$,
and $h$ vanish.

As in the Ridge calculation, we treat
$V_q$ and $V_h$ as given statistical
quantities and retain all terms through
quadratic order in $\Delta$.

The diagonal fluctuations can be
treated directly using the
single-parameter results. The
off-diagonal fluctuation $h$,
however, requires additional care.
Besides coupling the two parameter
estimates, it introduces correlations
between the projected Gaussian noise
variables. Both effects must be included
when expanding the noise-averaged test error.

At $G=Q\mathbf I$, the two coefficients
decouple, and the conditional risk is
the sum of the exact single-parameter
Lasso functions $R$ derived in
Eq.~\eqref{eq:Lasso_fixed_q_R}:
\begin{equation}
 \mathcal R(a,b,Q\mathbf I,L)
 =R(a,Q,L)+R(b,Q,L).
 \label{eq:lasso2d_decouple_new}
\end{equation}
The single-parameter expressions also
apply to negative true coefficients,
since the Gaussian noise distribution
is symmetric.

The diagonal contributions to the
quadratic expansion are determined by
$R_{qq}$ from Eq.~\eqref{eq:R_qq_explicit}.
For the off-diagonal contribution,
we introduce the coefficient
\begin{equation}
 \mathcal C_h(a,b,Q,L)
 =\frac{Q^2}{2}
 \left.
 \frac{\partial^2\mathcal R}{\partial h^2}
 \right|_{q_x=q_y=Q,\;h=0}.
\end{equation}
Here, the derivative is taken at fixed
$q_x$ and $q_y$ and includes the
dependence of the projected noise
covariance on $h$.

The resulting quadratic approximation is
\begin{equation}
\begin{aligned}
 E_{\mathrm{test}}^{\mathrm L}(\lambda)
 \simeq\sigma_\eta^2+\sigma_x^2\bigg[
 &R(a,Q,L)+R(b,Q,L)\\
 &+\frac{V_q}{2}
 \left(R_{qq}(a,Q,L)+R_{qq}(b,Q,L)\right)\\
 &+\frac{V_h}{Q^2}
 \mathcal C_h(a,b,Q,L)
 \bigg],
 \qquad L=M\lambda.
\end{aligned}
 \label{eq:lasso2d_fluct_new}
\end{equation}

Importantly, $\mathcal C_h$ can also
be evaluated analytically using only
the standard normal functions $\phi$
and $\Phi$.

For each $c\in\{a,b\}$, we define,
at $q=Q$ and $L=M\lambda$,
\begin{equation}
 \begin{gathered}
 u_{c,+}=\frac{cQ-L}{\sigma_\eta\sqrt Q},
 \qquad
 u_{c,-}=\frac{cQ+L}{\sigma_\eta\sqrt Q},\\
 P_c=\Phi(u_{c,+})+\Phi(-u_{c,-}),\\
 D_c=\frac{\phi(u_{c,+})-\phi(u_{c,-})}
 {\sigma_\eta\sqrt Q},\\
 R_c=R(c,Q,L),\qquad
 T_c=R_c-c^2(1-P_c).
 \end{gathered}
 \label{eq:lasso2d_primitives_new}
\end{equation}
Here, $P_c$ is the probability of a
nonzero estimate in the decoupled model,
$R_c$ is the corresponding noise-averaged
squared parameter error, and $T_c$ is
the contribution from the two nonzero
branches.

In terms of these quantities, the
coupling correction becomes
\begin{equation}
\begin{aligned}
 \mathcal C_h={}&
 P_aR_b+P_bR_a
 +2(T_aP_b+P_aT_b)\\
 &-Q\left(aD_aR_b+bD_bR_a\right)\\
 &-\frac{4\sigma_\eta^2}{Q}P_aP_b\\
 &+2\sigma_\eta^2
 \left(aD_aP_b+bD_bP_a\right).
\end{aligned}
 \label{eq:lasso2d_coupling_new}
\end{equation}
The derivation, including the changes
in the Gaussian covariance and the
Lasso selection boundaries, is given
in Appendix~\ref{app:calc_mse_2d_Lasso}.

Equations~\eqref{eq:lasso2d_fluct_new}
and \eqref{eq:lasso2d_coupling_new}
constitute the central result for
the two-parameter Lasso model.
Within the quadratic fluctuation
approximation, they apply to arbitrary
$a$, $b$, and $L$ and can be evaluated
without numerical Gaussian integration
or numerical differentiation.

Two limiting cases provide consistency
checks. For $L=0$, Ridge and Lasso
coincide with unregularized least squares.
In this limit,
$\mathcal C_h=2\sigma_\eta^2/Q$,
and Eq.~\eqref{eq:lasso2d_fluct_new}
reduces to the $\lambda=0$ limit of
Eq.~\eqref{eq:ridge2d_approx}.

For $L\to\infty$, both estimates
vanish, $P_a,P_b\to0$, and
$\mathcal C_h\to0$. The test error
therefore approaches
$\sigma_\eta^2+\sigma_x^2(a^2+b^2)$,
as expected for the zero estimator.

\subsubsection{Optimal regularization parameter}

The optimal Lasso regularization parameter
is obtained by minimizing the test error
in Eq.~\eqref{eq:lasso2d_fluct_new}.
All required derivatives can be expressed
analytically in terms of $\phi$ and $\Phi$,
so that the optimum can be determined
by solving a one-dimensional equation.
The explicit expressions, including the
calculation of the corresponding improvement
$I_{\mathrm L}$, are given in
Appendix~\ref{app:lasso2d_optimality}.

The comparison with Ridge regularization,
including the analytical limiting regimes,
is discussed in the following section.

\subsection{Comparison of Ridge and Lasso for two parameters}
\label{sec:comparison_2d}

Having derived the test errors and optimal
regularization parameters for Ridge and Lasso,
we compare both methods in three characteristic
regimes: both true parameters are large, one
is large and the other small, or both are small.

To identify the leading behavior, we first
consider the zeroth-order approximation
$G=Q\mathbf I$, neglecting the fluctuations
characterized by $V_q$ and $V_h$.
We introduce the dimensionless quantities
\begin{equation}
 \alpha=\frac{|a|\sqrt Q}{\sigma_\eta},
 \qquad
 \beta=\frac{|b|\sqrt Q}{\sigma_\eta},
 \qquad
 t=\frac{L}{\sigma_\eta\sqrt Q},
 \label{eq:lasso2d_dimensionless_new}
\end{equation}
and the characteristic error scale
$K=\sigma_x^2\sigma_\eta^2/Q$.

The Lasso test error follows directly
from the single-parameter function
$f(\alpha,t)$ introduced in
Eq.~\eqref{eq:fluct1d_lasso_f}:
\begin{equation}
 E_{\mathrm{test}}^{\mathrm L}(t)
 =\sigma_\eta^2+
 K\left[f(\alpha,t)+f(\beta,t)\right].
\end{equation}
For Ridge, the optimal regularization
parameter from Eq.~\eqref{eq:ridge2d_lambda_opt}
gives
\begin{equation}
 I_{\mathrm R}
 =K\frac{4}{2+\alpha^2+\beta^2}.
 \label{eq:lasso2d_ridge_dimless_new}
\end{equation}
These expressions provide the basis
for the following limiting cases.

\subsubsection{Both parameters large.}
\label{sec:comparison_2d_large}

For $\alpha,\beta\gg1$, the optimal
Lasso threshold approaches zero.
Expanding the test error around
$t=0$ gives
\begin{equation}
 t_{\mathrm{opt}}
 \simeq\phi(\alpha)+\phi(\beta),
 \qquad
 I_{\mathrm L}\simeq
 2K\left[\phi(\alpha)+\phi(\beta)\right]^2.
 \label{eq:lasso2d_large_large_new}
\end{equation}
Thus, the Lasso improvement is
exponentially small in the squared
signal-to-noise ratios. 
In contrast,
the Ridge improvement decreases
algebraically,
$I_{\mathrm R}\simeq
4K/(\alpha^2+\beta^2)$.
Consequently, Ridge is preferable
in this regime.

\subsubsection{One parameter large, the other small.}
\label{sec:comparison_2d_small_large}

We consider $\alpha\gg1$ and $\beta\ll1$.
In the limit $\alpha\to\infty$,
the optimal Lasso threshold can
be expanded as
\begin{equation}
\begin{aligned}
 t_{\mathrm{opt}}
 &=t_0\left(1-\frac{\beta^2}{2}\right)
 +O(\beta^4),\\
 t_0[1+2\Phi(-t_0)]&=2\phi(t_0),
 \qquad t_0\simeq0.43633.
\end{aligned}
\label{eq:lasso2d_mixed_threshold_new}
\end{equation}
The corresponding improvement is
\begin{equation}
 I_{\mathrm L}
 =K\left[
 0.337400(1-\beta^2)+O(\beta^4)
 \right].
 \label{eq:lasso2d_mixed_improvement_new}
\end{equation}
By comparison, Ridge yields
$I_{\mathrm R}\simeq4K/\alpha^2$.
Therefore, Lasso retains a finite
improvement as $\alpha\to\infty$,
whereas the Ridge improvement vanishes.

This advantage is related to the ability
of Lasso to suppress the small parameter
without strongly affecting the large one.
Indeed, for $\alpha\to\infty$ and $\beta=0$,
the optimal Lasso improvement satisfies
the relation
\begin{equation}
 \frac{I_{\mathrm L}}{K}
 =P(\hat b=0)
 =2\Phi(t_0)-1
 \simeq0.337400.
 \label{eq:lasso2d_selection_improvement}
\end{equation}
Here, $P(\hat b=0)$ is the probability
that the truly vanishing parameter is
set to zero. This provides a direct
connection between coefficient selection
and the improvement achieved by Lasso.

\subsubsection{Both parameters small.}
\label{sec:comparison_2d_small}

For $\alpha,\beta\ll1$, the true
parameters are small compared to
the noise-induced uncertainty of
their estimates. In this regime,
both methods benefit from strongly
suppressing the fitted coefficients.

For Lasso, the optimal threshold
becomes large as $\alpha,\beta\to0$.
In the limit of complete suppression,
the squared parameter error equals
$a^2+b^2$. For small but nonzero
parameters, a finite threshold can
yield a slightly smaller error:
\begin{equation}
 E_{\mathrm{test,opt}}^{\mathrm L}
 =\sigma_\eta^2+\sigma_x^2(a^2+b^2)
 -\delta E_{\mathrm L},
 \label{eq:lasso2d_small_small_new}
\end{equation}
where $\delta E_{\mathrm L}\geq0$ is
exponentially small in the inverse
squared signal-to-noise ratios.

With $S=\alpha^2+\beta^2$, the
Lasso improvement therefore becomes
\begin{equation}
 \frac{I_{\mathrm L}}{K}
 =2-S+\frac{\delta E_{\mathrm L}}{K}.
\end{equation}
For Ridge, Eq.~\eqref{eq:lasso2d_ridge_dimless_new}
gives
\begin{equation}
 \frac{I_{\mathrm R}}{K}
 =\frac{4}{2+S}
 =2-S+\frac{S^2}{2}+O(S^3).
\end{equation}
Both methods approach the same
improvement as $a,b\to0$.
However, the positive algebraic
correction for Ridge dominates the
exponentially small Lasso correction
for sufficiently small nonzero
parameters, making Ridge preferable
in this regime. The asymptotic behavior is discussed in
Appendix~\ref{app:lasso2d_small_small}.

In summary, Ridge is favored when
both parameters are small or both
are large, whereas Lasso can be
substantially better when one parameter
is small and the other large.
The essential mechanism is selective
shrinkage: Lasso can suppress a small
coefficient while largely retaining
the information associated with a
large coefficient.

The limiting results above refer
to $G=Q\mathbf I$. The effects of
training-feature fluctuations are
described by the quadratic corrections
in Eqs.~\eqref{eq:ridge2d_approx}
and \eqref{eq:lasso2d_fluct_new},
where $V_q$ and $V_h$ enter as
given statistical quantities.
Their implications for the mixed-parameter
regime are discussed in
Appendix~\ref{app:eps_eff_calculation}.

\section{Discussion}

\subsection{Comparison of analytical equations with scikit-learn simulations}

To validate the analytical expressions for the expected
test error $E_{\mathrm{test}}$ and the corresponding
improvement $I$, we compare the theoretical predictions
with numerical simulations using the \texttt{Ridge} and
\texttt{Lasso} estimators implemented in scikit-learn.

Unless otherwise stated, we use $b=0.7$ and $M=8$
for the single-parameter model and $a=0.1$, $b=10$,
and $M=16$ for the two-parameter model.
In both cases, $\sigma_\eta^2=1$ and
$\sigma_x^2=1/3$, with $N-M=20$ test observations.
The parameters are summarized in
\cref{tab:parameters}.

The training features are generated using randomized
Latin hypercube sampling (LHS) \cite{mckay.2000}
on $[-1,1]$, independently for each feature dimension.
The test features are sampled independently and
uniformly from the same interval. Both procedures
yield a second moment of $\sigma_x^2=1/3$.
The observation noise is independent and Gaussian
with zero mean and variance $\sigma_\eta^2$.

All simulation averages are obtained from
$10{,}000$ independent repetitions, each with
newly generated training features, observation
noise, and test data.

\begin{table}[h]
\centering
\caption{Reference parameters used for the comparison
between analytical predictions and scikit-learn simulations.}
\label{tab:parameters}
\begin{tabular}{lcc}
\hline
 & Single-parameter model & Two-parameter model \\
\hline
$a$ & -- & $0.1$ \\
$b$ & $0.7$ & $10$ \\
$\sigma_\eta$ & $1$ & $1$ \\
$M$ & $8$ & $16$ \\
$N-M$ & $20$ & $20$ \\
$\sigma_x^2$ & $1/3$ & $1/3$ \\
$\sigma_y^2$ & -- & $1/3$ \\
\hline
\end{tabular}
\end{table}

\subsubsection{Ridge regularization for the single-parameter model}
\label{sec_Ridge_errors}

\begin{figure}[h!]
    \centering
    \includegraphics[width=\textwidth]{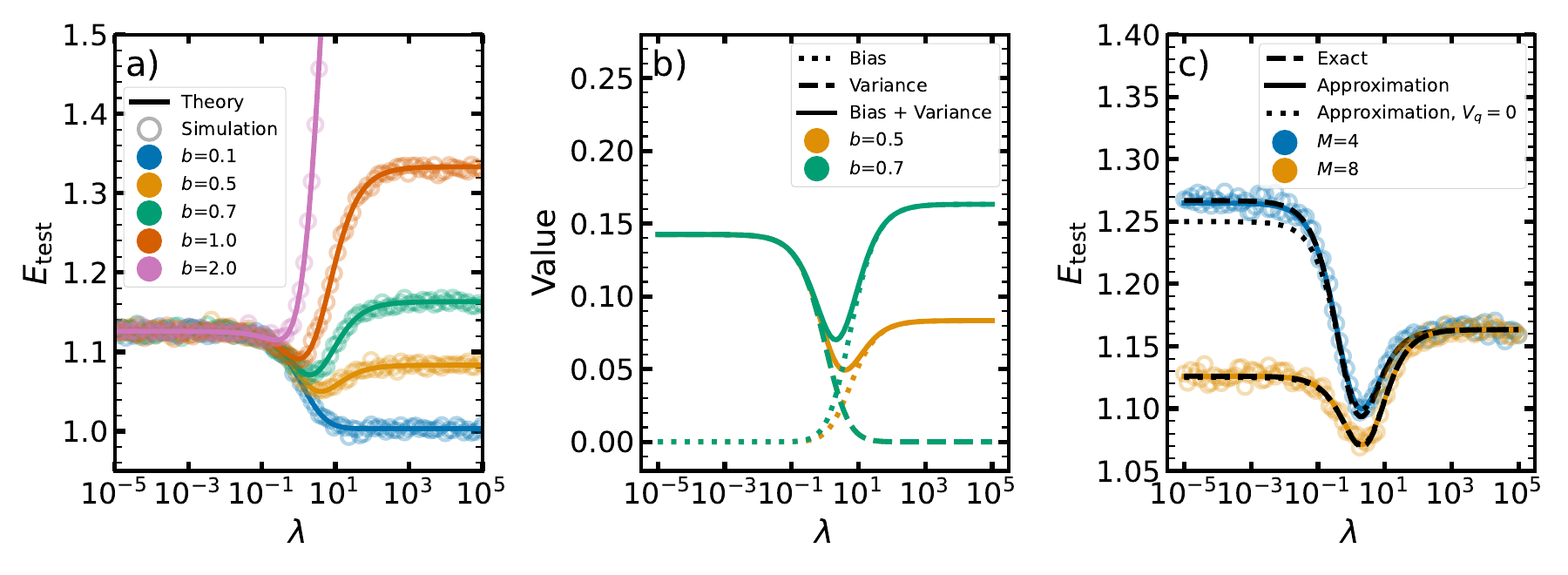}
    \caption{
    a) Comparison of the test error $E_{\mathrm{test}}(\lambda)$
    obtained from the quadratic-fluctuation approximation
    (lines) and simulations (circles) for Ridge regularization.
    b) Bias-variance decomposition of the test error.
    c) Comparison of the exact test error with the mean
    approximation ($V_q=0$) and the quadratic-fluctuation
    approximation for different training-set sizes $M$.
    }
    \label{fig:figure_1}
\end{figure}

As a first consistency check, we compare the test errors
predicted by the quadratic-fluctuation approximation with
simulations for different values of $b$ in
\cref{fig:figure_1}a. Excellent agreement is observed
over the entire range of $\lambda$.
The position of the minimum follows the exact relation
$\lambda_{\mathrm{opt}}^{\mathrm R}=\sigma_\eta^2/b^2$
derived in Section~\ref{sec:fluctuation_1d_ridge}.

\cref{fig:figure_1}b illustrates the bias-variance
decomposition discussed in
Section~\ref{sec:test_error_1d_ridge}.
The leading variance contribution is proportional to
$\sigma_\eta^2 Q/(Q+\lambda)^2$ and decreases with
increasing $\lambda$, independently of $b$.
In contrast, the squared bias increases with $\lambda$
and is proportional to $b^2\lambda^2/(Q+\lambda)^2$.
Their competition determines the minimum of the
test error.

To assess the importance of training-feature fluctuations,
\cref{fig:figure_1}c compares the exact test error with
the mean approximation ($V_q=0$) and the
quadratic-fluctuation approximation.
For $M=8$, both approximations agree closely with
the exact result. For $M=4$, the fluctuations become
more relevant: the mean approximation noticeably
underestimates $E_{\mathrm{test}}(0)$, whereas the
quadratic-fluctuation approximation remains close
to the exact solution, slightly overestimating
the minimum.

The dependence of the deviations on $M$ is analyzed
further in \cref{fig:app_figure_7}. Additional
dependencies on $M$, $\sigma_\eta^2$, and
$\sigma_x^2$ are illustrated in
\autoref{fig:app_figure_9}a--c.

\subsubsection{Lasso regularization for the single-parameter model}

\begin{figure}[h!]
    \centering
    \includegraphics[width=\linewidth]{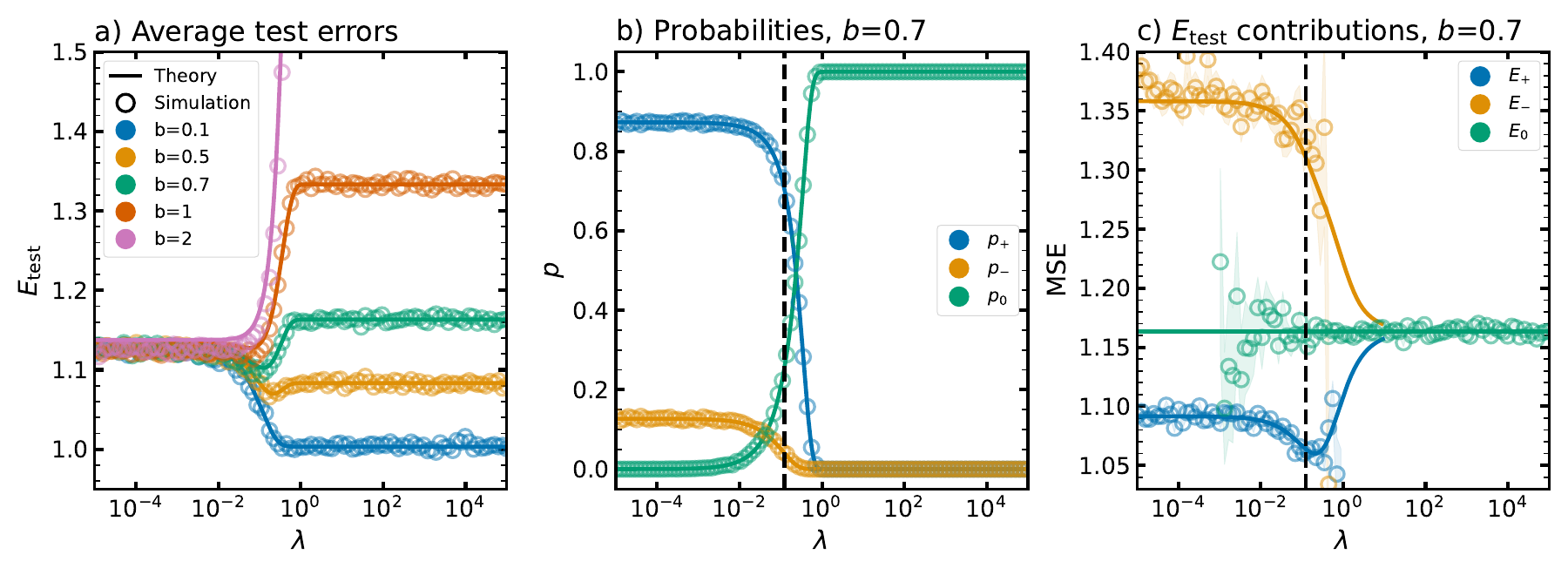}
    \caption{Comparison between analytical predictions (lines)
    and simulations (circles) for Lasso regularization.
    a) Test error $E_{\mathrm{test}}(\lambda)$.
    b) Probabilities $p_+(\lambda)$, $p_-(\lambda)$,
    and $p_0(\lambda)$ for positive, negative, and zero
    estimates, respectively.
    c) Corresponding conditional test errors
    $E_+(\lambda)$, $E_-(\lambda)$, and $E_0(\lambda)$.
    The dashed vertical line indicates $\lambda_{\mathrm{opt}}$.}
    \label{fig:figure_2}
\end{figure}

Figure~\ref{fig:figure_2}a shows excellent agreement
between the analytical Lasso test errors and simulations
for different values of $b$. Compared to Ridge regularization,
the minima are generally shallower, particularly for large $b$,
consistent with the exponential suppression of the Lasso
improvement discussed in Section~\ref{sec:comparison_1d}.
Additional dependencies on $M$, $\sigma_\eta^2$, and
$\sigma_x^2$ are shown in \autoref{fig:app_figure_9}d--f.

The probabilities of positive, negative, and zero estimates
are shown in \cref{fig:figure_2}b.
Since $b>0$, positive estimates are more likely than
negative ones. With increasing $\lambda$, both $p_+$
and $p_-$ decrease, while $p_0$ increases.
Thus, Lasso progressively suppresses the fitted coefficient,
reducing the effect of noise but eventually introducing
an increasing bias.

The corresponding conditional test errors are shown in
\cref{fig:figure_2}c. We observe $E_+<E_0<E_-$.
While $E_0=\sigma_\eta^2+b^2\sigma_x^2$ is independent
of $\lambda$, $E_+$ exhibits a minimum near
$\lambda_{\mathrm{opt}}$.
The total test error results from the probability-weighted
contributions of these three cases.

The analytical probabilities and conditional errors
also agree well with simulations. Larger statistical
uncertainties occur when the corresponding selection
events become rare, particularly for $E_0$ at very
small $\lambda$ and for $E_\pm$ at strong regularization.

\subsubsection{Ridge and Lasso regularization for the two-parameter model}

\begin{figure}[h!]
    \centering
    \includegraphics[width=0.5\linewidth]{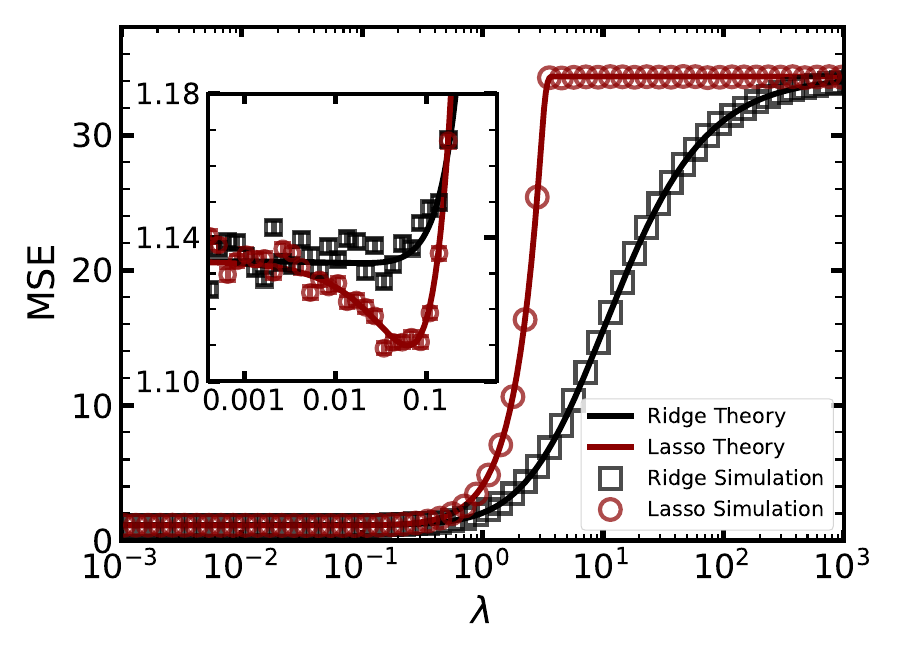}
    \caption{Comparison of the test error
    $E_{\mathrm{test}}(\lambda)$ for Ridge and Lasso
    regularization in the two-parameter model with
    $a=0.1$ and $b=10$. The inset shows the region
    around the minima.}
    \label{fig:figure_3}
\end{figure}

We now compare the analytical predictions with simulations
for the two-parameter model. In \cref{fig:figure_3},
we consider $a=0.1$ and $b=10$, corresponding to
one small and one large true parameter relative to
the noise-induced uncertainty of their estimates.
As predicted in Section~\ref{sec:comparison_2d},
Lasso achieves a lower minimum test error than Ridge
regularization. While Lasso exhibits a pronounced
minimum, the Ridge minimum is much shallower.

For strong regularization, both methods approach
the error of the zero estimator,
$E_{\mathrm{test}}=\sigma_\eta^2+
\sigma_x^2(a^2+b^2)\simeq34.34$.
This limit is approached much more rapidly by Lasso.
Overall, the analytical predictions agree closely
with the simulations.

The accuracy of the quadratic-fluctuation approximation
for Ridge is examined further in
\cref{fig:app_figure_8}.
Compared to the single-parameter model, the
fluctuation corrections are more important,
mainly because of the additional off-diagonal
fluctuations characterized by $V_h$.
For LHS, $V_q$ decreases as $1/M$, whereas
$V_h$ grows approximately linearly with $M$.
Nevertheless, the relative fluctuation strength
$V_h/Q^2$ decreases as $1/M$.
For $M=16$, including the quadratic corrections
reduces the deviations from the exact Ridge
test errors from approximately one percent
to the per-mille range.

\begin{figure}[h]
    \centering
    \includegraphics[width=\linewidth]{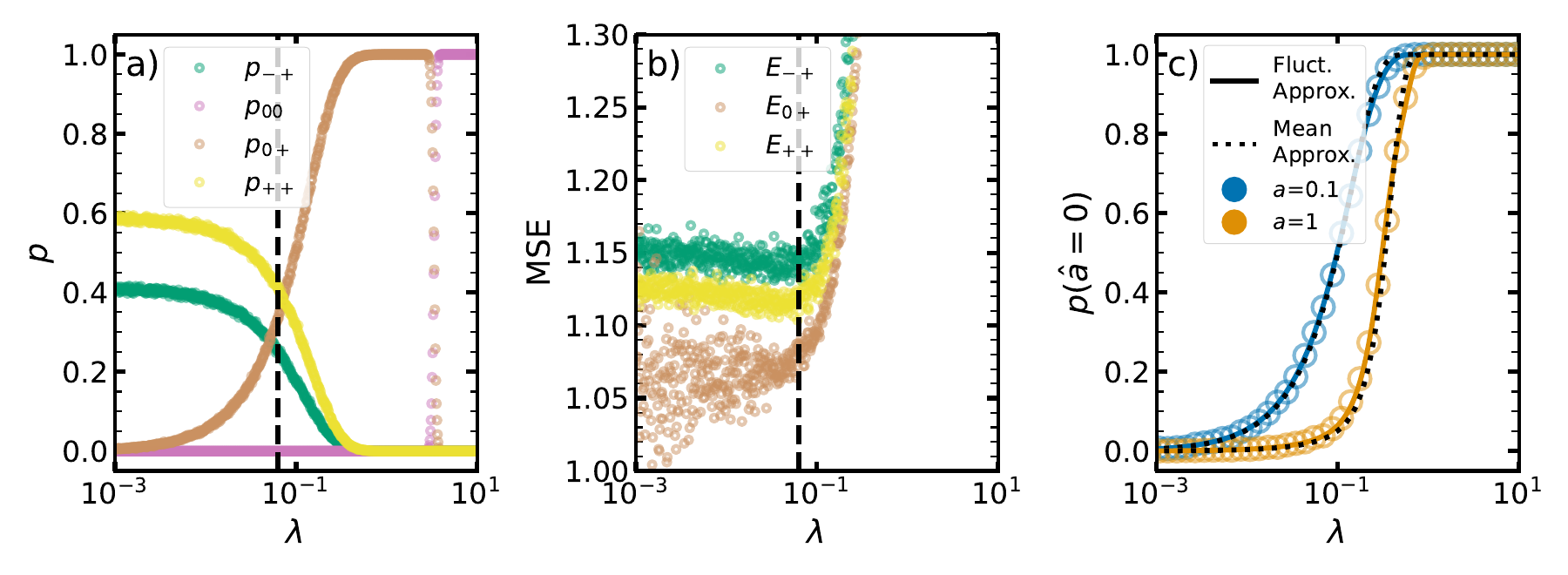}
    \caption{Numerically determined a) selection
    probabilities and b) corresponding conditional
    test errors for Lasso regularization in the
    two-parameter model with $a=0.1$ and $b=10$. The first and second
    indices indicate the signs of $\hat a$ and
    $\hat b$, respectively, with $0$ denoting a
    vanishing coefficient. Only the dominant
    selection cases are shown. The black dashed
    lines indicate $\lambda_{\mathrm{opt}}$. c) Comparison of the numerically determined selection probability $p(\hat{a}=0)$ with analytical results for $a=0.1$ and $a=1$ with fixed $b=10$. The straight lines indicate the full quadratic-fluctuation approximation for the features, while the dotted lines indicates the approximation using only the mean of the features.}
    \label{fig:figure_4}
\end{figure}

Figure~\ref{fig:figure_4} provides further insight
into the mechanism underlying the advantage of
Lasso in this regime. While the total test error
can be calculated analytically, as demonstrated
in Fig.~\ref{fig:figure_3}, the decomposition
into conditional probabilities and test errors
for the different estimator regions is shown
here only for numerical simulations.
An analytical calculation of these conditional
quantities is possible using the KKT regions
defined in Appendix~\ref{app:solve_equations_Lasso},
but is not required for the subsequent analysis. 
Instead, we calculate only the probability that 
the coefficient with the smaller true parameter 
is set to zero. The calculation, including the 
quadratic fluctuation corrections, is presented 
in Appendix~\ref{app:lasso2d_probabilities}.

For small and intermediate $\lambda$, the large
coefficient $\hat b$ remains predominantly positive,
whereas the smaller coefficient $\hat a$ can be
positive, negative, or zero. With increasing
regularization, $p_{-+}$ and $p_{++}$ decrease,
while $p_{0+}$ increases. Thus, Lasso increasingly
suppresses the small coefficient without strongly
affecting the large one. 

This explains the pronounced minimum in the total
test error: suppressing the small coefficient
reduces the noise-induced error, while retaining
the large coefficient avoids a substantial bias.
Only for much stronger regularization does
$p_{00}$ become dominant, causing the test error
to approach that of the zero estimator.

The conditional test errors in
\cref{fig:figure_4}b further illustrate this
behavior. In particular, the $(0,+)$ case
provides a relatively small prediction error
because the small coefficient is suppressed
while the large one is retained.
The overall test error depends on both these
conditional errors and their probabilities.

Comparing the quantity $p(\hat a =0)$ obtained 
from numerical simulations and analytical calculations
in \cref{fig:figure_4}c, we observe excellent agreement.
Note that this probability is also well represented 
when considering an approximation including only the mean
feature values. The deviations between both approaches 
increase very slightly with increasing $a$.

\subsection{Comparison of Ridge and Lasso regularization}

\subsubsection{One-dimensional parameter scan}

\begin{figure}
    \centering
    \includegraphics[width=\linewidth]{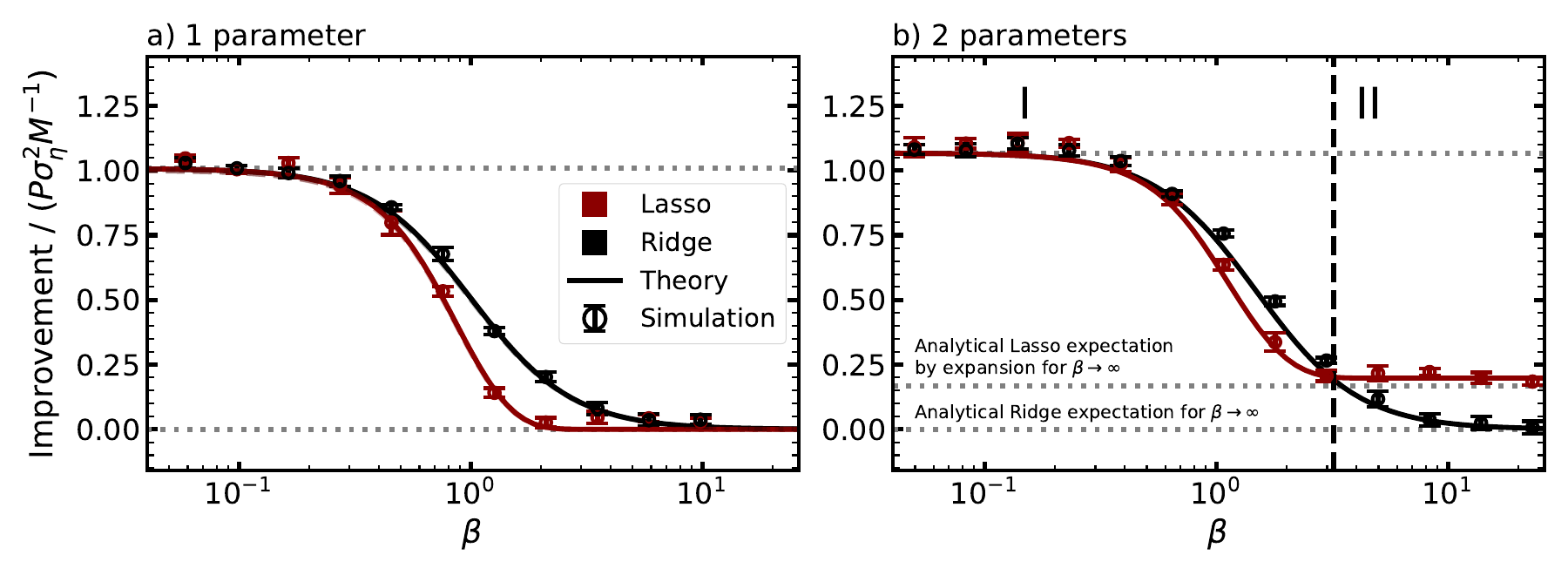}
    \caption{Normalized improvement achieved by Ridge and
    Lasso regularization for data generated from
    $z=bx+\eta$ with varying $b$.
    a) Fit with a single-parameter model.
    b) Fit with a two-parameter model containing an
    additional coefficient with true value zero.
    The vertical dashed line marks the crossover
    between Ridge and Lasso in panel b.
    The horizontal dotted lines indicate the limiting
    improvements for the present model.}
    \label{fig:figure_5}
\end{figure}

We now compare the improvements achieved by Ridge and
Lasso more systematically. The data are generated from
$z=bx+\eta$, with varying $b$, and fitted using either
a single-parameter model or a two-parameter model
with an additional coefficient whose true value is zero.
This allows us to examine how an unnecessary fit
parameter affects the relative performance of the
two regularization methods.

For each value of $b$, the optimal regularization
parameter is determined by minimizing the expected
test error. We compare the resulting improvements,
defined in Eq.~\eqref{eq:improvement_1d}, using
\begin{equation}
    \Delta I=I_{\mathrm{Ridge}}-I_{\mathrm{Lasso}}.
\end{equation}
Thus, $\Delta I>0$ indicates an advantage of Ridge,
whereas $\Delta I<0$ favors Lasso.

Figure~\ref{fig:figure_5}a shows the normalized
improvement
$I^{\mathrm{norm}}=I/(P\sigma_\eta^2/M)$,
where $P$ is the number of fitted parameters,
as a function of
\begin{equation}
    \beta=\frac{b\sqrt Q}{\sigma_\eta}.
\end{equation}

For $b\to0$, both methods achieve the same limiting
improvement, as derived in
Eq.~\eqref{eq:improvement_small_b_1d}.
For large $b$, Ridge retains an algebraically
decreasing improvement,
$I_{\mathrm{Ridge}}\propto b^{-2}$,
whereas the Lasso improvement is exponentially
suppressed, as discussed in
Section~\ref{sec:comparison_1d}.
Ridge also yields the larger improvement for the
intermediate parameter values considered here.

The dimensionless parameter $\beta$ combines the
dependence on the feature and noise variances.
For example, approximating $q$ by its mean $Q$
in the Ridge result gives
\begin{equation}
    I_{\mathrm{Ridge}}^{\mathrm{norm}}
    \approx \frac{1}{1+\beta^2}.
\end{equation}
Thus, increasing the feature variance or decreasing
the noise level has the same effect as increasing
$b$ in the normalized representation.

The situation changes when an additional, unnecessary
parameter is included in the fit
(\cref{fig:figure_5}b).
For small $\beta$ (regime I), Ridge provides the
larger improvement, consistent with the limit
of two small parameters discussed in
Section~\ref{sec:comparison_2d_small}.
For large $\beta$ (regime II), however, the Lasso
improvement approaches a finite plateau, whereas
the Ridge improvement continues to decrease.

This behavior agrees with the mixed-parameter limit
derived in Section~\ref{sec:comparison_2d_small_large}.
Lasso can suppress the unnecessary coefficient while
largely retaining the relevant one. Ridge, in
contrast, shrinks both coefficients simultaneously.
Consequently, introducing an additional fit parameter
can reverse the relative performance of the two
regularization methods.

\subsubsection{Two-dimensional parameter scan}

\begin{figure}
    \centering
    \includegraphics[width=\textwidth]{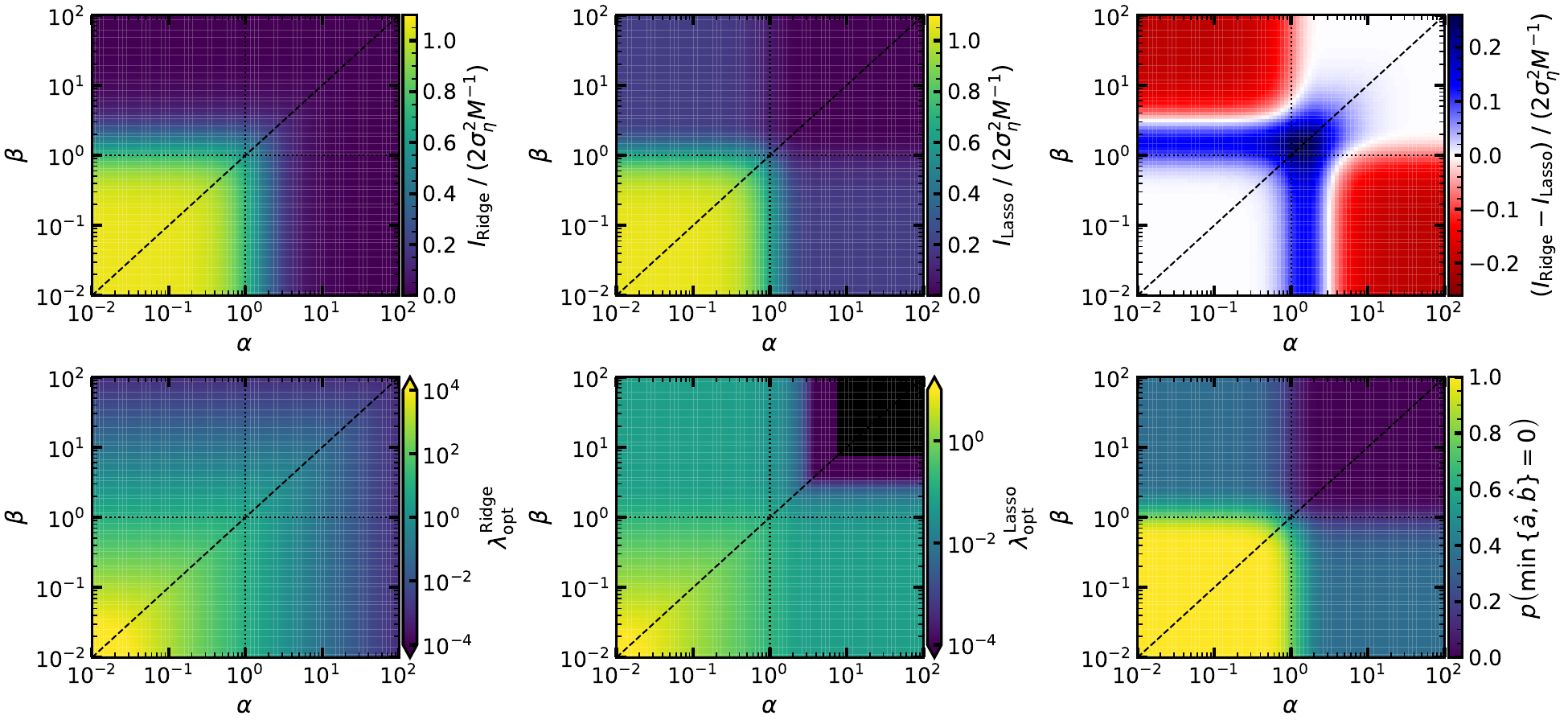}
    \caption{Dependence of the normalized improvement,
    optimal regularization parameter, and coefficient
    selection probability on the dimensionless true
    parameters $\alpha$ and $\beta$.
    a) Normalized Ridge improvement.
    b) Normalized Lasso improvement.
    c) Difference between the normalized improvements
    of Ridge and Lasso.
    d) Optimal Ridge regularization parameter.
    e) Optimal Lasso regularization parameter.
    f) Probability $p(\hat{c}=0)$, where $c$ is 
    the smaller of $a$ and $b$, that the coefficient 
    with the smaller true parameter is estimated as 
    zero by Lasso at $\lambda_\mathrm{opt}$.
    Both parameter axes are logarithmic, as are the
    color scales for the optimal regularization
    parameters.
    The dashed line indicates $\alpha=\beta$,
    and the dotted lines indicate $\alpha=1$
    and $\beta=1$.}
    \label{fig:figure_6}
\end{figure}

We now vary both true parameters simultaneously
to obtain a more complete picture of the relative
performance of Ridge and Lasso regularization.
The normalized improvements are shown as functions
of $\alpha$ and $\beta$ in \cref{fig:figure_6}.

For Ridge regularization (\cref{fig:figure_6}a),
the improvement is largest when both parameters
are small and decreases continuously as either
parameter increases. In contrast, the Lasso
improvement (\cref{fig:figure_6}b) exhibits
distinct regimes, depending on whether both
parameters are small, both are large, or one
is small and the other large. In particular,
the mixed regimes show an intermediate plateau,
in agreement with the analytical results of
Section~\ref{sec:comparison_2d}.

Interestingly, the optimal Lasso regularization
parameter in \cref{fig:figure_6}e exhibits
very similar transitions between these regimes.
Thus, changes in the achievable improvement
are closely associated with changes in the
optimal regularization strength. Both reflect
the transition from suppressing both coefficients,
through selectively suppressing the smaller one,
to retaining both coefficients with little
regularization. This behavior contrasts with
Ridge, whose optimal regularization parameter
depends only on the sum of the squared true
parameters (\cref{fig:figure_6}d).

The underlying selection mechanism is illustrated
in \cref{fig:figure_6}f, showing the analytically
calculated probability $p(\min\{\hat a, \hat b\}=0)$
that the coefficient
with the smaller true parameter is set to zero 
at regularization strength $\lambda_\mathrm{opt}$.
It corresponds to the probability $p(\hat a=0)$ 
illustrated in \cref{fig:figure_4}c when $\hat a$
is the smaller parameter.
This probability is high when both parameters 
are small, low when both are large, and takes
intermediate values in the mixed regimes.
Its transitions are closely related to those
observed for the Lasso improvement and the
optimal regularization parameter.

Finally, \cref{fig:figure_6}c directly compares
the improvements of both methods. Ridge is
preferable when both parameters are small
or both are large, whereas Lasso performs
better when one parameter is small and the
other large. This advantage arises because
Lasso can suppress the smaller coefficient
without strongly affecting the larger one.

For the model systems considered here,
these results suggest that Lasso is particularly
useful when the true parameters differ strongly
in magnitude relative to their noise-induced
uncertainties, while Ridge is generally preferable
otherwise.

\section{Generalization to models with an arbitrary number of parameters}

The quadratic-fluctuation approach can be extended to
models with $P$ fitting parameters. We consider the
same assumptions as for the two-parameter model:
independently generated, symmetric feature dimensions
with identical second moments. The Gram matrix $G$
and the parameter vectors are generalized to
$P$ dimensions, while
$G=Q\mathbf I+\Delta$, with $Q=M\sigma_x^2$.
The variances of the diagonal and off-diagonal
elements of $\Delta$ are denoted by $V_q$ and $V_h$,
respectively.

For Ridge regularization, we introduce
$B=\|\boldsymbol\beta\|_2^2$, the sum of the
squared true parameters. Generalizing the
quadratic expansion in Section~4.1 gives
\begin{align}
 E_{\mathrm{test}}^{\mathrm R}(\lambda)\simeq{}&
 \sigma_\eta^2+
 \sigma_x^2
 \frac{B\lambda^2+P\sigma_\eta^2Q}
 {(Q+\lambda)^2}
 \nonumber\\
 &+\sigma_x^2
 \frac{V_q+(P-1)V_h}{(Q+\lambda)^4}
 \left[
 3B\lambda^2+
 P\sigma_\eta^2(Q-2\lambda)
 \right].
 \label{eq:ridge_general_d_approx}
\end{align}
The optimal regularization parameter is
\begin{equation}
 \lambda_{\mathrm{opt}}^{\mathrm R}
 =\frac{P\sigma_\eta^2}{B}.
 \label{eq:ridge_general_d_lambda_opt}
\end{equation}
As in the two-parameter case, this result is exact
for the symmetric feature distributions considered
here. The corresponding improvement follows by
inserting $\lambda_{\mathrm{opt}}^{\mathrm R}$
into Eq.~\eqref{eq:ridge_general_d_approx} and
subtracting the result from the unregularized
test error.

For Lasso regularization, the generalization
is particularly simple. The test error becomes
\begin{equation}
\begin{aligned}
 E_{\mathrm{test}}^{\mathrm L}(\lambda)
 \simeq \sigma_\eta^2+\sigma_x^2\bigg[
 &\sum_{i=1}^{P}R(\beta_i,Q,L)\\
 &+\frac{V_q}{2}
 \sum_{i=1}^{P}R_{qq}(\beta_i,Q,L)\\
 &+\frac{V_h}{Q^2}
 \sum_{1\le i<j\le P}
 \mathcal C_h(\beta_i,\beta_j,Q,L)
 \bigg],
 \qquad L=M\lambda.
\end{aligned}
 \label{eq:lasso_general_d_fluct_new}
\end{equation}
Importantly, the coupling correction is obtained
by summing the same two-parameter function
$\mathcal C_h$ derived in Section~4.2 over all
parameter pairs. No additional coupling functions
involving three or more parameters are required
at quadratic order. Such contributions can arise
only at higher orders in the matrix fluctuations.

The optimal Lasso regularization parameter is
again obtained by minimizing the test error
with respect to $L$. The procedure described in
Appendix~\ref{app:lasso2d_optimality} applies
with the corresponding sums over parameters
and parameter pairs.

These generalizations remain valid within
the quadratic-fluctuation approximation,
provided the fluctuations of the Gram matrix
are sufficiently small. As the number of
parameters increases, this condition becomes
more restrictive. Moreover, defining the
improvement relative to unregularized regression
requires a well-defined unregularized test error.

\section{Conclusion}

We have developed an analytical framework for comparing
Ridge and Lasso regularization in simple linear regression
models with one or two fitting parameters. By averaging
over Gaussian observation noise, we obtained expressions
for the expected test error and the corresponding optimal
regularization parameters.

To account for fluctuations of the training features,
which are particularly relevant for small training sets,
we introduced a systematic quadratic-fluctuation expansion.
This approach allows us to evaluate the test errors without
averaging numerically over different training sets.
For models with two parameters, the fluctuations of the
coupling between the features provide an important
additional contribution. The analytical predictions
show good agreement with numerical simulations, even
for relatively small training sets.

For the single-parameter model, Ridge generally provides
a larger improvement than Lasso, consistent with the
different asymptotic behavior derived for the two methods.
The situation changes already for two parameters.
When both true parameters are small or both are large
relative to their noise-induced uncertainties,
Ridge is preferable. In contrast, Lasso can achieve
a substantially lower test error when one parameter
is small and the other large. This advantage arises
from its ability to suppress the smaller coefficient
without strongly affecting the larger one.

Importantly, the smaller parameter need not be exactly
zero. The relevant quantities are the dimensionless
ratios $|a|\sqrt{Q}/\sigma_\eta$ and
$|b|\sqrt{Q}/\sigma_\eta$, which compare the true
parameters with the statistical uncertainty of their
estimates. Thus, the relative performance of Ridge
and Lasso depends not only on the parameter values
but also on the noise level and the amount of
training data.

The quadratic-fluctuation approach can also be
generalized to models with more than two parameters.
For Lasso, all coupling contributions at quadratic
order can be expressed using the same two-parameter
function, summed over all parameter pairs. The
accuracy of this approximation, however, requires
sufficiently small fluctuations of the Gram matrix.

Overall, our results provide a quantitative explanation
of the different regularization mechanisms and suggest
that Lasso is particularly advantageous for models
containing coefficients of strongly different
magnitudes relative to their uncertainties.
For the other regimes investigated here, Ridge
is generally preferable. Although the analysis
focuses on simple models, it provides useful
insight into the choice between these two
regularization methods.

\bibliographystyle{unsrt}
\bibliography{literature}

\appendix
\crefalias{section}{appendix}
\crefname{appendix}{Appendix}{Appendices}
\Crefname{appendix}{Appendix}{Appendices}
\newpage

\section{Exact averaging over the training features for Ridge regularization}
\label{app:k_calculation_Ridge}

The Ridge test error in Eq.~\eqref{eq:e_test_Ridge}
requires averaging over the training-feature
quantity $q=\sum_{i=1}^M x_i^2$.
We show that this average can be reduced to a
one-dimensional integral without sampling
the training features.

We use the integral representations
\begin{equation}
 \frac{1}{q+\lambda}
 =\int_0^\infty e^{-t(q+\lambda)}\,dt,
 \qquad
 \frac{1}{(q+\lambda)^2}
 =\int_0^\infty t e^{-t(q+\lambda)}\,dt.
\end{equation}
Together with the identity
\begin{equation}
 \frac{q}{(q+\lambda)^2}
 =\frac{1}{q+\lambda}
 -\frac{\lambda}{(q+\lambda)^2},
\end{equation}
this allows us to write the exact Ridge test
error as
\begin{equation}
\begin{aligned}
 E_\mathrm{test}(\lambda)
 =\sigma_\eta^2+\sigma_x^2
 \int_0^\infty &e^{-\lambda t}G_0(t)\\
 &\times\left[
 b^2\lambda^2t+
 \sigma_\eta^2(1-\lambda t)
 \right]\,dt,
\end{aligned}
\label{eq:Ridge_exact_integral}
\end{equation}
where
\begin{equation}
 G_0(t)=\left\langle e^{-tq}\right\rangle_q.
\end{equation}

It remains to determine $G_0(t)$ for
Latin hypercube sampling (LHS).
The interval $[-1,1]$ is divided into
$M$ equally sized intervals
\begin{equation}
 I_j=[a_j,a_{j+1}],
 \qquad
 a_j=-1+\frac{2(j-1)}{M},
 \quad j=1,\ldots,M+1.
\end{equation}
One feature value is drawn independently
and uniformly from each interval.
Since $q$ is the sum of their squares,
the average factorizes:
\begin{equation}
 G_0(t)=\prod_{j=1}^M g_j(t),
 \label{eq:Ridge_G0_LHS}
\end{equation}
with
\begin{equation}
 g_j(t)=\frac{M}{2}
 \int_{a_j}^{a_{j+1}}e^{-tx^2}\,dx.
\end{equation}
Evaluating these integrals gives
\begin{equation}
 g_j(t)=\frac{M\sqrt{\pi}}{4\sqrt{t}}
 \left[
 \operatorname{erf}(\sqrt{t}\,a_{j+1})
 -\operatorname{erf}(\sqrt{t}\,a_j)
 \right],
 \label{eq:Ridge_g_LHS}
\end{equation}
with $g_j(0)=1$.

Thus, $G_0(t)$ is explicitly known, and
Eq.~\eqref{eq:Ridge_exact_integral}
provides the exact feature average required
for Ridge regularization.
Only a one-dimensional numerical integration
remains, without Monte Carlo sampling or an
approximation of the distribution of $q$.

The result holds for arbitrary finite $M$
and $\lambda>0$. At $\lambda=0$, the
unregularized test error is finite provided
$\langle 1/q\rangle_q$ exists, which is the
case for the LHS scheme considered here
when $M\geq3$.

\section{Truncated Gaussian moments and conditional test errors for Lasso regularization}
\label{app_calc_epsilon}

In this appendix, we evaluate the 
non-normalized truncated
Gaussian moments introduced in
Eq.~\eqref{eq:Lasso_J_def} and derive the
conditional test errors for positive, negative,
and zero Lasso estimates.

For fixed training features, the noise variable
$\epsilon=-\boldsymbol{x}\cdot\boldsymbol{\eta}$
follows a Gaussian distribution with zero mean
and variance $s^2(q)=\sigma_\eta^2q$.
Its probability density is
\begin{equation}
    G_s(\epsilon)
    =\frac{1}{s}\phi\left(\frac{\epsilon}{s}\right),
\end{equation}
where $s=s(q)$ and the dependence on $q$
is omitted for brevity.

The zeroth moment for an arbitrary interval
$[a,d]$ is given by
\begin{equation}
    \int_a^d G_s(\epsilon)\,d\epsilon
    =\Phi\left(\frac{d}{s}\right)
    -\Phi\left(\frac{a}{s}\right).
\end{equation}

For the first moment, we use
\begin{equation}
    \frac{dG_s(\epsilon)}{d\epsilon}
    =-\frac{\epsilon}{s^2}G_s(\epsilon).
\end{equation}
Consequently,
\begin{equation}
\begin{aligned}
    \int_a^d \epsilon G_s(\epsilon)\,d\epsilon
    &=-s^2\int_a^d
      \frac{dG_s(\epsilon)}{d\epsilon}
      \,d\epsilon\\
    &=s^2\left[G_s(a)-G_s(d)\right].
\end{aligned}
\end{equation}

Similarly, integration by parts yields
\begin{equation}
\begin{aligned}
    \int_a^d \epsilon^2G_s(\epsilon)\,d\epsilon
    &=-s^2\int_a^d
      \epsilon\frac{dG_s(\epsilon)}{d\epsilon}
      \,d\epsilon\\
    &=s^2\bigg[
      \Phi\left(\frac{d}{s}\right)
      -\Phi\left(\frac{a}{s}\right)\\
    &\qquad
      +aG_s(a)-dG_s(d)
      \bigg].
\end{aligned}
\end{equation}

To obtain the moments for a positive Lasso
estimate, we choose $a=-\infty$ and $d=bq-L$,
where $L=M\lambda$.
Using $u_+=(bq-L)/s(q)$, we obtain
\begin{equation}
\begin{aligned}
    J_0^+ &=\Phi(u_+),\\
    J_1^+ &=-s(q)\phi(u_+),\\
    J_2^+ &=s^2(q)
      \left[\Phi(u_+)-u_+\phi(u_+)\right].
\end{aligned}
\end{equation}

For a negative estimate, the integration
interval is $a=bq+L$ and $d=\infty$.
With $u_-=(bq+L)/s(q)$,
we analogously find
\begin{equation}
\begin{aligned}
    J_0^- &=1-\Phi(u_-),\\
    J_1^- &=s(q)\phi(u_-),\\
    J_2^- &=s^2(q)
      \left[1-\Phi(u_-)+u_-\phi(u_-)\right].
\end{aligned}
\end{equation}

These are the results given in
Eq.~\eqref{eq:Lasso_J_results}.
They are exact for every fixed $q>0$ and
do not rely on a large-$M$ approximation.

\paragraph{Conditional test errors.}

The moments $J_m^\pm$ are not normalized
by the probabilities of the corresponding
intervals. For fixed $q$, the normalized
conditional moments would be $J_m^\pm/J_0^\pm$.
However, after averaging over the training
features, the appropriate probabilities are
\begin{equation}
    p_\pm(\lambda)
    =\left\langle J_0^\pm(q,L)
    \right\rangle_q,
    \qquad L=M\lambda.
\end{equation}

The squared parameter errors for positive
and negative estimates are
$(\epsilon+L)^2/q^2$ and
$(\epsilon-L)^2/q^2$, respectively.
Expanding these expressions and using the
truncated moments gives the conditional
test errors
\begin{equation}
    E_\pm(\lambda)
    =\sigma_\eta^2+
    \frac{\sigma_x^2}{p_\pm(\lambda)}
    \left\langle
    \frac{
      J_2^\pm
      \pm 2LJ_1^\pm
      +L^2J_0^\pm
    }{q^2}
    \right\rangle_q.
    \label{eq:test_error_plus}
\end{equation}
Here, the upper and lower signs correspond
to positive and negative estimates.
The normalization involves the fully
averaged probabilities $p_\pm(\lambda)$,
rather than the probabilities for
individual realizations of $q$.

When the estimate is zero, the squared
parameter error equals $b^2$. Therefore,
the corresponding test error is independent
of $\lambda$:
\begin{equation}
    E_0=\sigma_\eta^2+b^2\sigma_x^2.
    \label{eq:test_error_zero}
\end{equation}

Combining the three cases, the total
test error can equivalently be written as
\begin{equation}
    E_\mathrm{test}(\lambda)
    =p_+(\lambda)E_+(\lambda)
    +p_-(\lambda)E_-(\lambda)
    +p_0(\lambda)E_0.
    \label{eq:test_error_Lasso}
\end{equation}
This decomposition is equivalent to
Eq.~\eqref{eq:Lasso_exact_R}.
It allows the contributions associated
with the different signs of the estimate
to be analyzed separately, but is not
required for evaluating the total test error.

The remaining averages over $q$ depend
on the sampling method used for the
training features. 

\section{Determination of the optimal Lasso regularization parameter}
\label{app:Lasso_optimality}

We derive the condition for the optimal
regularization parameter by differentiating
the expected Lasso test error.

For fixed $q$, the three contributions
corresponding to positive, zero, and
negative estimates give
\begin{equation}
\begin{aligned}
E_\mathrm{test}(\lambda\mid q)
=\sigma_\eta^2+\frac{\sigma_x^2}{q^2}
\biggl[
&\int_{-\infty}^{bq-L}
(\epsilon+L)^2G_s(\epsilon)\,d\epsilon\\
&+b^2q^2\int_{bq-L}^{bq+L}
G_s(\epsilon)\,d\epsilon\\
&+\int_{bq+L}^{\infty}
(\epsilon-L)^2G_s(\epsilon)\,d\epsilon
\biggr],
\end{aligned}
\end{equation}
where $L=M\lambda$ and
$G_s(\epsilon)=\phi(\epsilon/s)/s$,
with $s=s(q)=\sigma_\eta\sqrt q$.

Since the integration boundaries depend
on $\lambda$, differentiation produces
terms from both the integrands and the
boundaries. Using
\begin{equation}
    \frac{d(bq-L)}{d\lambda}=-M,
    \qquad
    \frac{d(bq+L)}{d\lambda}=M,
\end{equation}
the sum of the boundary contributions
inside the square brackets is
\begin{equation}
\begin{aligned}
&-Mb^2q^2G_s(bq-L)\\
&+Mb^2q^2
 \left[G_s(bq-L)+G_s(bq+L)\right]\\
&-Mb^2q^2G_s(bq+L)=0.
\end{aligned}
\end{equation}
The cancellation follows because the
squared parameter error is continuous
across both boundaries.

Only the derivatives of the integrands
remain:
\begin{equation}
\begin{aligned}
\frac{dE_\mathrm{test}(\lambda\mid q)}
{d\lambda}
=\frac{2M\sigma_x^2}{q^2}
\biggl[
&\int_{-\infty}^{bq-L}
(\epsilon+L)G_s(\epsilon)\,d\epsilon\\
&-\int_{bq+L}^{\infty}
(\epsilon-L)G_s(\epsilon)\,d\epsilon
\biggr].
\end{aligned}
\label{eq:Lasso_derivative_fixed_q}
\end{equation}

Using the truncated Gaussian moments
from Eq.~\eqref{eq:Lasso_J_def} and
averaging over $q$ gives
\begin{equation}
    \frac{dE_\mathrm{test}}{d\lambda}
    =2M\sigma_x^2
    \left\langle
    \frac{
    J_1^+-J_1^-
    +L(J_0^++J_0^-)
    }{q^2}
    \right\rangle_q.
    \label{eq:Lasso_derivative_J}
\end{equation}

Substituting the analytical results
from Eq.~\eqref{eq:Lasso_J_results},
we obtain
\begin{equation}
\begin{aligned}
\frac{dE_\mathrm{test}}{d\lambda}
=2M\sigma_x^2
\biggl\langle\frac{1}{q^2}
\Bigl[
&L\left(\Phi(u_+)+1-\Phi(u_-)\right)\\
&-s(q)
\left(\phi(u_+)+\phi(u_-)\right)
\Bigr]\biggr\rangle_q.
\end{aligned}
\label{eq:Lasso_derivative}
\end{equation}

Setting this derivative to zero and using
$L=M\lambda$ gives the implicit
optimality condition reported in
Eq.~\eqref{eq:lambda_opt_Lasso}.

We finally consider the derivative
at $\lambda=0^+$. The two thresholds
then coincide:
\begin{equation}
    u_+=u_-=u_0
    =\frac{b\sqrt q}{\sigma_\eta}.
\end{equation}
Consequently, Eq.~\eqref{eq:Lasso_derivative}
reduces to
\begin{equation}
\begin{aligned}
\left.
\frac{dE_\mathrm{test}}{d\lambda}
\right|_{\lambda=0^+}
&=-4M\sigma_x^2
\left\langle
\frac{s(q)\phi(u_0)}{q^2}
\right\rangle_q\\
&=-4M\sigma_x^2\sigma_\eta
\left\langle
q^{-3/2}
\phi\left(\frac{b\sqrt q}{\sigma_\eta}\right)
\right\rangle_q<0.
\end{aligned}
\end{equation}

This is the exact result given in
Eq.~\eqref{eq:Lasso_derivative_zero}.
It is strictly negative for finite $b$
and $\sigma_\eta>0$, provided the
required average is finite.

The remaining averages over $q$ depend
on the sampling method used for the
training features. They can be evaluated
numerically or approximated analytically
using the fluctuation approach introduced
in Section~\ref{sec:fluctuation_1d}.

\section{Large-$b$ approximation for Lasso regularization}
\label{app:Lasso_large_b}

We consider the limit of large $b$, keeping
$M$, $\sigma_x^2$, and $\sigma_\eta^2$ fixed.

For sufficiently large $b$, the fitted parameter
is almost always positive, and regularization
mainly introduces a squared bias proportional
to $\lambda^2$. We therefore expect the optimal
regularization parameter to become small and
expand the test error around $\lambda=0$.

The first derivative was obtained in
Eq.~\eqref{eq:Lasso_derivative_zero}.
Introducing
\begin{equation}
    A(b)=
    \left\langle
    q^{-3/2}
    \phi\left(
    \frac{b\sqrt q}{\sigma_\eta}
    \right)
    \right\rangle_q,
\end{equation}
we can write
\begin{equation}
   \frac{dE_\mathrm{test}(0^+)}{d\lambda}
    =-4M\sigma_x^2\sigma_\eta A(b).
\end{equation}

The second derivative follows from
Eq.~\eqref{eq:Lasso_derivative_J}.
At $\lambda=0$, we have
\begin{equation}
    J_0^++J_0^-=1,
    \qquad
    \left.
    \frac{d}{d\lambda}
    (J_1^+-J_1^-)
    \right|_{\lambda=0}=0.
\end{equation}
Consequently,
\begin{equation}
    \frac{d^2E_\mathrm{test}(0^+)}{d\lambda^2}
    =2M^2\sigma_x^2
    \left\langle q^{-2}\right\rangle_q.
\end{equation}

The quadratic expansion therefore reads
\begin{equation}
\begin{aligned}
    E_\mathrm{test}(\lambda)
    \simeq E_\mathrm{test}(0)
    &-4M\sigma_x^2\sigma_\eta A(b)\lambda\\
    &+M^2\sigma_x^2
    \left\langle q^{-2}\right\rangle_q
    \lambda^2.
\end{aligned}
\end{equation}

Minimizing this expression yields
\begin{equation}
    \lambda_\mathrm{opt}
    \simeq
    \frac{2\sigma_\eta}{M}
    \frac{A(b)}
    {\left\langle q^{-2}\right\rangle_q}.
\end{equation}
The corresponding improvement is
\begin{equation}
    I_\mathrm{L}
    \simeq
    4\sigma_x^2\sigma_\eta^2
    \frac{A(b)^2}
    {\left\langle q^{-2}\right\rangle_q}.
    \label{eq:Lasso_improvement_large_b}
\end{equation}
This is the result reported in
Eq.~\eqref{eq:improvement_large_b_Lasso}.

For the LHS scheme considered here,
$q$ has a strictly positive lower bound
$q_\mathrm{min}$ when $M\geq3$. Therefore,
\begin{equation}
    A(b)\leq
    \frac{1}{\sqrt{2\pi}q_\mathrm{min}^{3/2}}
    \exp\left(
    -\frac{b^2q_\mathrm{min}}
    {2\sigma_\eta^2}
    \right).
\end{equation}
Within the quadratic approximation,
the improvement is thus exponentially
suppressed with increasing $b^2$, with
an upper bound proportional to
\begin{equation}
    I_\mathrm{L}
    \lesssim
    \exp\left(
    -\frac{b^2q_\mathrm{min}}
    {\sigma_\eta^2}
    \right).
\end{equation}

This asymptotic argument assumes that the
global minimum lies in the small-$\lambda$
regime, as expected for sufficiently large
$b$. It does not constitute a rigorous proof
of the global optimum, and the exponential
bound does not determine the exact
asymptotic decay rate.

For sampling schemes allowing arbitrarily
small $q$, such an exponential bound
need not hold.

\section{Variances of training-feature scalar products}
\label{app:ridge2d_sampling}

We calculate the variances
$V_q=\operatorname{Var}(q_x)$ and
$V_h=\langle h^2\rangle$, where
\begin{equation}
 q_x=\sum_{i=1}^M x_i^2,\qquad
 h=\sum_{i=1}^M x_i y_i.
\end{equation}
We consider Latin hypercube sampling (LHS)
from the interval $[-1,1]$, as used
throughout this work. The two feature
dimensions are generated independently,
with independent random permutations
of the sampled values. Their second
moments are
\begin{equation}
 \sigma_x^2=\langle x_i^2\rangle=\frac13,
 \qquad Q=\langle q_x\rangle=\frac M3.
\end{equation}

\paragraph{Variance of the diagonal scalar product.}

For LHS, the interval $[-1,1]$ is
divided into $M$ equal intervals,
and one value is drawn independently
and uniformly from each interval.
Before applying the random permutation,
these values can be written as
\begin{equation}
 x_j=c_j+u_j,\qquad
 c_j=-1+\frac{2j-1}{M},\qquad
 u_j\sim\mathrm{Uniform}[-1/M,1/M].
 \label{eq:ridge2d_LHS_setup}
\end{equation}

Since $q_x$ is unaffected by the
permutation, its variance follows
from the independent contributions
$x_j^2$:
\begin{equation}
\begin{aligned}
 V_q
 &=\sum_{j=1}^M\operatorname{Var}(x_j^2),\\
 \operatorname{Var}(x_j^2)
 &=\frac{4c_j^2}{3M^2}
   +\frac4{45M^4}.
\end{aligned}
\label{eq:ridge2d_LHS_q_intermediate}
\end{equation}
Using
$\sum_jc_j^2=(M^2-1)/(3M)$,
we obtain
\begin{equation}
 V_q=\frac4{9M}-\frac{16}{45M^3}.
 \label{eq:ridge2d_LHS_q}
\end{equation}

\paragraph{Variance of the off-diagonal scalar product.}

For the cross product
$h=\sum_i x_i y_i$, the two
feature columns are independently
generated and randomly permuted.
Although the columns are independent,
the permutation introduces correlations
between different entries within
each column.

For $i\ne j$, we obtain
\begin{equation}
\begin{aligned}
 \langle x_i x_j\rangle
 &=\frac{
 \left\langle(\sum_k x_k)^2\right\rangle
 -\sum_k\langle x_k^2\rangle}
 {M(M-1)}\\
 &=-\frac{M+1}{3M^2},
\end{aligned}
\label{eq:ridge2d_LHS_cross}
\end{equation}
where we have used
$\langle(\sum_kx_k)^2\rangle=1/(3M)$.

Since the two feature columns are
independent and $\langle h\rangle=0$,
the variance becomes
\begin{equation}
\begin{aligned}
 V_h
 &=\langle h^2\rangle\\
 &=\sum_{i,j}
 \langle x_ix_j\rangle
 \langle y_iy_j\rangle\\
 &=\frac M9+
 \frac{(M-1)(M+1)^2}{9M^3}.
\end{aligned}
\label{eq:ridge2d_LHS_h}
\end{equation}

\paragraph{Comparison with random sampling.}

It is instructive to compare these
results with independent random sampling
(RS), where all feature values are
drawn independently and uniformly
from $[-1,1]$.

Using $\langle x_i^2\rangle=1/3$
and $\langle x_i^4\rangle=1/5$,
we directly obtain
\begin{equation}
 V_q^{\mathrm{RS}}
 =M\left(\frac15-\frac19\right)
 =\frac{4M}{45},
 \qquad
 V_h^{\mathrm{RS}}=\frac M9.
 \label{eq:ridge2d_RS}
\end{equation}
The different scaling with $M$
is particularly noteworthy:
\begin{equation}
\begin{aligned}
 V_q^{\mathrm{LHS}}&=O(M^{-1}),
 &V_q^{\mathrm{RS}}&=O(M),\\
 V_h^{\mathrm{LHS}}&=O(M),
 &V_h^{\mathrm{RS}}&=O(M).
\end{aligned}
\end{equation}

Thus, LHS strongly suppresses
the fluctuations of the diagonal
scalar products compared with RS.
In contrast, the fluctuations
of the off-diagonal scalar product
remain of the same leading order.
Indeed, $V_h$ is slightly larger
for LHS than for RS because of
the correlations introduced by
the random permutations.

Consequently, although LHS
substantially reduces the diagonal
fluctuations, the off-diagonal
fluctuations remain relevant
in the quadratic approximation
for two-parameter models.

\section{Exact solution and test error for 2D-Ridge regularization}
\label{app:ridge2d_exact}
The Gram matrix $G$ and the vectors $\boldsymbol\beta$ and
$\boldsymbol\xi$ are defined in Eq.~\eqref{eq:ridge2d_G}.
The Ridge estimator satisfies the matrix equation
\eqref{eq:ridge2d_vector_eq}, where
$\hat{\boldsymbol\beta}=(\hat a,\hat b)^\mathsf T$.
With $\mathcal D=(q_x+\lambda)(q_y+\lambda)-h^2$,
\begin{equation}
 (G+\lambda\mathbf I)^{-1}=\frac1{\mathcal D}
 \begin{pmatrix}q_y+\lambda&-h\\-h&q_x+\lambda\end{pmatrix},
 \label{eq:ridge2d_inverse}
\end{equation}
which yields Eqs.~\eqref{eq:ridge2d_est_a} and
\eqref{eq:ridge2d_est_b}. For fixed training features,
\begin{equation}
 \langle\boldsymbol\xi\rangle_\eta=0,\qquad
 \langle\boldsymbol\xi\boldsymbol\xi^\mathsf T\rangle_\eta
 =\sigma_\eta^2G.
 \label{eq:ridge2d_cov_matrix}
\end{equation}
Using Eq.~\eqref{eq:ridge2d_vector_eq}, the squared
parameter error averaged over the training noise at fixed $G$ is
\begin{equation}
\begin{aligned}
 \left\langle\|\hat{\boldsymbol\beta}
 -\boldsymbol\beta\|^2\right\rangle_{\eta\mid G}
 ={}&\lambda^2\boldsymbol\beta^\mathsf T
 (G+\lambda\mathbf I)^{-2}\boldsymbol\beta\\
 &+\sigma_\eta^2\operatorname{Tr}
 \left[G(G+\lambda\mathbf I)^{-2}\right].
\end{aligned}
\end{equation}
Inserting this expression into Eq.~\eqref{eq:test_error_2D_general}
produces the exact test error in Eq.~\eqref{eq:ridge2d_exact_error}.
Differentiation gives
\begin{equation}
 \frac{dE_{\mathrm{test}}}{d\lambda}
 =2\sigma_x^2\left\langle
 \lambda\boldsymbol\beta^\mathsf T F(G)\boldsymbol\beta
 -\sigma_\eta^2\operatorname{Tr}F(G)
 \right\rangle_G,
 \qquad F(G)=G(G+\lambda\mathbf I)^{-3}.
 \label{eq:ridge2d_derivative_exact}
\end{equation}
The feature distribution is invariant under the exchange
$\boldsymbol x\leftrightarrow\boldsymbol y$ and under
$\boldsymbol y\mapsto-\boldsymbol y$, which changes only the
sign of $h$. With $S=\operatorname{diag}(1,-1)$,
$G(q_x,q_y,-h)=SG(q_x,q_y,h)S$ and consequently
$F(q_x,q_y,-h)=SF(q_x,q_y,h)S$.
Thus the matrix element $F_{12}$ is odd in $h$ and $F_{11},F_{22}$ are even;
therefore $\langle F_{12}\rangle_G=0$ and
$\langle F_{11}\rangle_G=\langle F_{22}\rangle_G$.

To make the diagonal contributions explicit, set
$A=q_x+\lambda$, $B=q_y+\lambda$, and $\mathcal D=AB-h^2$.
Using $F=(G+\lambda\mathbf I)^{-2}
-\lambda(G+\lambda\mathbf I)^{-3}$ yields
\begin{align}
 F_{11}&=\frac{B^2+h^2}{\mathcal D^2}
 -\lambda\frac{B^3+(A+2B)h^2}{\mathcal D^3},
 \label{eq:ridge2d_F11}\\
 F_{22}&=\frac{A^2+h^2}{\mathcal D^2}
 -\lambda\frac{A^3+(B+2A)h^2}{\mathcal D^3}.
 \label{eq:ridge2d_F22}
\end{align}
Thus, the symmetry relations give
\begin{equation}
 \left\langle\boldsymbol\beta^\mathsf T F(G)\boldsymbol\beta
 \right\rangle_G
 =\frac{a^2+b^2}{2}\left\langle\operatorname{Tr}F(G)
 \right\rangle_G,
 \label{eq:ridge2d_quadratic_sym}
\end{equation}
and Eq.~\eqref{eq:ridge2d_derivative_exact} becomes
\begin{equation}
 \frac{dE_{\mathrm{test}}}{d\lambda}
 =2\sigma_x^2\left[
 \frac{a^2+b^2}{2}\lambda-\sigma_\eta^2\right]
 \left\langle\operatorname{Tr}
 \left[G(G+\lambda\mathbf I)^{-3}\right]\right\rangle_G.
 \label{eq:ridge2d_derivative_factor}
\end{equation}
Since the trace is positive for nondegenerate training sets,
the derivative vanishes only when the square bracket is zero,
which gives Eq.~\eqref{eq:ridge2d_lambda_opt}.

At $\lambda=\lambda_{\mathrm{opt}}^{\mathrm{Ridge}}$,
the same symmetry argument also applies to
$(G+\lambda\mathbf I)^{-2}$. Using
Eq.~\eqref{eq:ridge2d_exact_error} and the identity
\begin{equation}
 \lambda(G+\lambda\mathbf I)^{-2}
 +G(G+\lambda\mathbf I)^{-2}
 =(G+\lambda\mathbf I)^{-1}
 \label{eq:ridge2d_opt_identity}
\end{equation}
give
\begin{equation}
 E_{\mathrm{test}}(\lambda_{\mathrm{opt}}^{\mathrm{Ridge}})
 =\sigma_\eta^2+\sigma_x^2\sigma_\eta^2
 \left\langle\operatorname{Tr}\left[
 (G+\lambda_{\mathrm{opt}}^{\mathrm{Ridge}}\mathbf I)^{-1}
 \right]\right\rangle_G.
 \label{eq:ridge2d_opt_test}
\end{equation}
Subtracting the unregularized result yields
\begin{equation}
 I_{\mathrm{Ridge}}=\sigma_x^2\sigma_\eta^2
 \left\langle\operatorname{Tr}\left[
 G^{-1}-(G+\lambda_{\mathrm{opt}}^{\mathrm{Ridge}}\mathbf I)^{-1}
 \right]\right\rangle_G.
 \label{eq:ridge2d_improvement_exact}
\end{equation}
\section{Quadratic-fluctuation approximation for 2D-Ridge regularization}
\label{app:ridge2d_approx}
Using $G=Q\mathbf I+\Delta$ from
Eq.~\eqref{eq:ridge2d_QD}, we set $D=Q+\lambda$.
The expansion parameter is the dimensionless matrix $\Delta/D$.
Its root-mean-square magnitude can be characterized by
\begin{equation}
 \frac12\left\langle\left\|\frac{\Delta}{D}
 \right\|_{\mathrm F}^2\right\rangle_G
 =\frac{V_q+V_h}{D^2},\qquad
 \|A\|_{\mathrm F}^2=\operatorname{Tr}(A^\mathsf TA).
 \label{eq:ridge2d_relative}
\end{equation}
The approximation is controlled by the size of this
ratio, with $V_q$ and $V_h$ treated as given variances.
No particular dependence on $M$ is assumed in the expansion.
We expand in $\Delta/D$ while retaining the full dependence on $\lambda$:
\begin{align}
 (G+\lambda\mathbf I)^{-2}
 &=\frac1{D^2}\left[\mathbf I-\frac{2\Delta}{D}
 +\frac{3\Delta^2}{D^2}+\cdots\right],
 \label{eq:ridge2d_expand_square}\\
 G(G+\lambda\mathbf I)^{-2}
 &=\frac{Q}{D^2}\mathbf I
 +\frac{D-2Q}{D^3}\Delta
 +\frac{3Q-2D}{D^4}\Delta^2+\cdots.
 \label{eq:ridge2d_expand_trace}
\end{align}
Sign and exchange symmetry imply
\begin{equation}
 \langle\Delta\rangle_G=0,\qquad
 \langle\Delta^2\rangle_G=(V_q+V_h)\mathbf I.
 \label{eq:ridge2d_delta_moments}
\end{equation}
Substitution into Eq.~\eqref{eq:ridge2d_exact_error} gives
Eq.~\eqref{eq:ridge2d_approx}, with terms cubic and higher
in $\Delta/D$ omitted.

The same expansion applied to
Eq.~\eqref{eq:ridge2d_improvement_exact}, using
\begin{equation}
 (G+\lambda\mathbf I)^{-1}
 =\frac1D\left[\mathbf I-\frac{\Delta}{D}
 +\frac{\Delta^2}{D^2}+\cdots\right],
 \label{eq:ridge2d_expand_inverse}
\end{equation}
yields Eq.~\eqref{eq:ridge2d_approx_improvement_main}.

\section{KKT conditions and solution regions of the two-parameter Lasso estimator}
\label{app:solve_equations_Lasso}

We derive the exact estimator for fixed training-feature matrix
$G=\left(\begin{smallmatrix}q_x&h\\h&q_y\end{smallmatrix}\right)$,
with $q_xq_y-h^2>0$, and fixed projected noise
$\boldsymbol\xi=(\xi_x,\xi_y)^\mathsf T$. Defining
$\boldsymbol w=G\boldsymbol\beta+\boldsymbol\xi$, the Lasso objective,
up to an additive constant, is
\begin{equation}
 \tfrac12\hat{\boldsymbol\beta}^\mathsf T G\hat{\boldsymbol\beta}
 -\boldsymbol w^\mathsf T\hat{\boldsymbol\beta}
 +L(|\hat a|+|\hat b|),\qquad L=M\lambda.
 \label{eq:lasso2d_KKT_objective_app}
\end{equation}

Since the absolute-value penalty is not differentiable at zero,
we use the Karush--Kuhn--Tucker (KKT) conditions \cite{Karush.1939, Kuhn.2014}, which generalize
the usual stationarity condition through subgradients. \cite{Tibshirani.2012}
For the Lasso objective, these conditions read
\begin{equation}
 G\hat{\boldsymbol\beta}-\boldsymbol w+L\boldsymbol s=0,
 \quad s_i=\operatorname{sgn}(\hat\beta_i)
 \ \text{for }\hat\beta_i\ne0,\quad |s_i|\le1\ \text{otherwise}.
 \label{eq:lasso2d_KKT_app}
\end{equation}

A compact construction covers all nine possible combinations
of positive, negative, and zero fitted coefficients.
Based on the considerations of Tibshirani and 
Taylor \cite{Tibshirani.2012}, we define the active
set $A\subseteq\{1,2\}$ as the indices
of the nonzero fitted coefficients. Thus, $A=\{1\}$ means
$\hat a\ne0$ and $\hat b=0$, whereas $A=\{1,2\}$ means
that both coefficients are nonzero.

For a given active set, we choose signs
$s_i\in\{-1,+1\}$ for $i\in A$. The candidate estimator is
\begin{equation}
 \hat{\boldsymbol\beta}_A
 =G_{AA}^{-1}(\boldsymbol w_A-L\boldsymbol s_A),
 \qquad
 \hat{\boldsymbol\beta}_{A^c}=0.
 \label{eq:lasso2d_active_app}
\end{equation}
Here, $A^c$ denotes the inactive indices, and $G_{AA}$
is the submatrix of $G$ corresponding to the active
coefficients. The candidate belongs to the assumed
region if and only if
\begin{equation}
 s_i\hat\beta_i>0\quad (i\in A),\qquad
 |w_j-G_{jA}\hat{\boldsymbol\beta}_A|\le L
 \quad(j\notin A).
 \label{eq:lasso2d_region_app}
\end{equation}
The first condition ensures the assumed signs of the
active coefficients, while the second ensures that
the inactive coefficients remain zero.

There are four sign combinations for $A=\{1,2\}$,
two for $A=\{1\}$, two for $A=\{2\}$, and one for
$A=\varnothing$. The empty-set condition is
$|w_1|\le L$ and $|w_2|\le L$.

For instance, when only the first coefficient is active,
we have $\hat a\ne0$ and $\hat b=0$, giving
\begin{equation}
 \hat a=\frac{w_1-Ls_1}{q_x},\qquad
 \hat b=0,\qquad
 s_1\hat a>0,\quad |w_2-h\hat a|\le L.
\end{equation}
When both coefficients are active,
\begin{equation}
 \begin{pmatrix}\hat a\\\hat b\end{pmatrix}
 =\frac1{q_xq_y-h^2}
 \begin{pmatrix}q_y&-h\\-h&q_x\end{pmatrix}
 \begin{pmatrix}w_1-Ls_1\\w_2-Ls_2\end{pmatrix}.
\end{equation}

The candidate satisfying the corresponding inequalities
is the unique minimizer. All region boundaries are
straight lines in the $(\xi_x,\xi_y)$ plane.
For fixed $G$, the projected noise has covariance
$\sigma_\eta^2G$; hence Gaussian probabilities and
truncated moments determine the conditional squared
error exactly. This region construction does not assume
that the two coordinates are independent or that the
fitted signs agree with the true signs.

\section{Analytical quadratic coupling correction for 2D-Lasso}
\label{app:calc_mse_2d_Lasso}

We derive the coefficient of $h^2$ in the exact noise-averaged
parameter error, keeping $q_x,q_y$ fixed. The complication is
that both the Lasso estimate and the covariance of the projected
Gaussian noise depend on $h$. The second derivative must also
account for the motion of the Lasso selection boundaries.

Write $q_1=q_x$, $q_2=q_y$ and $\beta_1=a$, $\beta_2=b$.
For $h=0$, the coordinates decouple, and with
$z_i=q_i\beta_i+\xi_i$ and
$S(z,L)=\operatorname{sgn}(z)(|z|-L)_+$,
\begin{equation}
 \hat\beta_i=\frac{S(z_i,L)}{q_i},\qquad
 e_i=\beta_i-\hat\beta_i,\qquad
 A_i=\mathbf1_{\{|z_i|>L\}}.
 \label{eq:lasso2d_ei_Ai_app}
\end{equation}
Here, $A_i$ indicates whether the $i$th fitted coefficient
is nonzero ($A_i=1$) or zero ($A_i=0$), corresponding
to the active and inactive cases introduced in
Appendix~\ref{app:solve_equations_Lasso}.

Define the following one-dimensional quantities, evaluated at
$q_i,\beta_i,L$:
\begin{equation}
 \begin{aligned}
 P_i&=\langle A_i\rangle_\xi,\\
 R_i&=\langle e_i^2\rangle_\xi,\\
 T_i&=\langle A_i e_i^2\rangle_\xi
     =R_i-\beta_i^2(1-P_i),\\
 D_i&=g_i(L)-g_i(-L),\qquad
 g_i(z)=\frac1{\sigma_\eta\sqrt{2\pi q_i}}
 \exp\!\left[-\frac{(z-q_i\beta_i)^2}{2\sigma_\eta^2q_i}\right].
 \end{aligned}
 \label{eq:lasso2d_1d_quantities_app}
\end{equation}
All are explicitly calculable through the one-dimensional
$J_m^\pm$ of Eq.~\eqref{eq:Lasso_J_results}; in particular
$P_i=J_0^++J_0^-$ and
$D_i=(\phi(u_{i,+})-\phi(u_{i,-}))
/(\sigma_\eta\sqrt{q_i})$.

\paragraph{Dependence of the estimator on $h$.}

From the KKT condition
in Eq.~\eqref{eq:lasso2d_KKT_app},
we obtain
\begin{equation}
 q_i(\hat\beta_i-\beta_i)
 +h(\hat\beta_j-\beta_j)
 =\xi_i-Ls_i,
 \qquad j\ne i.
\end{equation}
Using $e_i=\beta_i-\hat\beta_i$,
this becomes
\begin{equation}
 q_i e_i+h e_j=Ls_i-\xi_i.
\end{equation}
For an active coefficient, we therefore have
\begin{equation}
 e_i=\frac{Ls_i-\xi_i-he_j}{q_i},
 \label{eq:lasso2d_error_kkt_app}
\end{equation}
whereas $e_i=\beta_i$ on an inactive branch.

We now differentiate with respect to $h$ at fixed
$\boldsymbol\xi$, $q_i$ and $L$.
Within an active branch, the sign $s_i$ remains
constant, so that
\begin{equation}
 \frac{\partial e_i}{\partial h}
 =-\frac1{q_i}
 \left(e_j+h\frac{\partial e_j}{\partial h}\right).
\end{equation}
At $h=0$, this reduces to $-e_j/q_i$.
For an inactive coefficient, $e_i=\beta_i$
is locally independent of $h$, and its derivative
vanishes. Combining both cases using the indicator
$A_i$ defined in Eq.~\eqref{eq:lasso2d_ei_Ai_app},
we obtain, at $h=0$ and away from the selection boundaries,
\begin{equation}
 \left.\frac{\partial e_i}{\partial h}\right|_{h=0}
 =-\frac{A_i e_j}{q_i}.
 \label{eq:lasso2d_eprime_app}
\end{equation}

Differentiating a second time requires the distributional
boundary derivatives of the indicators $A_i$.
Since the argument of the soft-thresholding map is
$z_i+he_j$, its active region changes with $h$.
At $h=0$,
\begin{equation}
 \left.\frac{\partial A_i}{\partial h}\right|_{h=0}
 =e_j\big[\delta(z_i-L)-\delta(z_i+L)\big],
\end{equation}
and consequently
\begin{equation}
 \left.\frac{\partial^2 e_i}{\partial h^2}\right|_{h=0}
 =\frac{2A_iA_j e_i}{q_iq_j}
 -\frac{e_j^2}{q_i}
 \big[\delta(z_i-L)-\delta(z_i+L)\big].
 \label{eq:lasso2d_e2prime_app}
\end{equation}
The terms proportional to $\delta$ account for the
changing probability that a coefficient is set
exactly to zero.

\paragraph{Dependence of the Gaussian noise on $h$.}

For fixed $q_1,q_2$, the projected noise has covariance
$\sigma_\eta^2
\left(\begin{smallmatrix}q_1&h\\h&q_2\end{smallmatrix}\right)$.
For a sufficiently regular noise-dependent integrand $F$,
differentiation of the Gaussian expectation gives
\begin{equation}
 \frac{d}{dh}\langle F\rangle_{\xi\mid G}
 =\left\langle
 F_h+\sigma_\eta^2 F_{\xi_1\xi_2}
 \right\rangle_{\xi\mid G}.
 \label{eq:lasso2d_gaussian_heat_app}
\end{equation}
This identity also applies in the distributional sense to the
piecewise-smooth squared parameter error. Applying it twice
to $F=e_1^2+e_2^2$ and evaluating at $h=0$ gives
\begin{equation}
 \left.\frac{d^2}{dh^2}
 \langle F\rangle_{\xi\mid G}\right|_0
 =\left\langle
 F_{hh}+2\sigma_\eta^2 F_{h\xi_1\xi_2}
 +\sigma_\eta^4F_{\xi_1\xi_1\xi_2\xi_2}
 \right\rangle_{h=0}.
 \label{eq:lasso2d_heat_twice_app}
\end{equation}
At $h=0$ the last term vanishes, because $F$ is a sum of
functions of $\xi_1$ and $\xi_2$ separately.

From Eqs.~\eqref{eq:lasso2d_eprime_app} and
\eqref{eq:lasso2d_e2prime_app}, direct averaging over the
independent Gaussian variables at $h=0$ yields
\begin{equation}
 \begin{aligned}
 \frac12\langle F_{hh}\rangle_0={}&
 \frac{P_1R_2}{q_1^2}+\frac{P_2R_1}{q_2^2}
 +\frac{2(T_1P_2+P_1T_2)}{q_1q_2}\\
 &-\frac{\beta_1D_1R_2}{q_1}
  -\frac{\beta_2D_2R_1}{q_2}.
 \end{aligned}
 \label{eq:lasso2d_hh_part_app}
\end{equation}
For the covariance term, use
$\partial_{\xi_i}e_i=-A_i/q_i$ and
$\partial_{\xi_i}(A_ie_i)=-A_i/q_i
+\beta_i[\delta(z_i-L)-\delta(z_i+L)]$.
Then
\begin{equation}
 \begin{aligned}
 \sigma_\eta^2
 \langle F_{h\xi_1\xi_2}\rangle_0
 ={}&-2\sigma_\eta^2P_1P_2
 \left(\frac1{q_1^2q_2}+\frac1{q_1q_2^2}\right)\\
 &+\frac{2\sigma_\eta^2}{q_1q_2}
 (\beta_1D_1P_2+\beta_2D_2P_1).
 \end{aligned}
 \label{eq:lasso2d_cov_part_app}
\end{equation}
Equations~\eqref{eq:lasso2d_hh_part_app} and
\eqref{eq:lasso2d_cov_part_app} give the full coefficient of
$h^2$ in the exact fixed-$(q_1,q_2)$ risk. Setting
$q_1=q_2=Q$ and writing it as $\mathcal C_h/Q^2$
reproduces Eq.~\eqref{eq:lasso2d_coupling_new}.
No numerical differentiation is needed.

As a consistency check, at $L=0$ we have
$P_i=1$, $T_i=R_i=\sigma_\eta^2/q_i$
and $D_i=0$. The complete coupling coefficient reduces to
\begin{equation}
 \sigma_\eta^2\left(
 \frac1{q_1^2q_2}+\frac1{q_1q_2^2}
 \right),
\end{equation}
which agrees with the $h^2$ expansion of the exact
unregularized expression
$\sigma_\eta^2\operatorname{Tr}(G^{-1})
=\sigma_\eta^2(q_1+q_2)/(q_1q_2-h^2)$.
At $L\to\infty$, both fitted parameters are zero,
so the conditional risk is $a^2+b^2$ and the coupling
correction vanishes. These limits verify both the
covariance contribution and the moving-boundary terms.

\section{Probability of a vanishing Lasso coefficient}
\label{app:lasso2d_probabilities}

We calculate the probability that one of the
two fitted Lasso coefficients vanishes.
This quantity is used in Fig.~6f.
Unlike the calculation of the conditional
test errors, it does not require the
separate evaluation of all nine KKT regions.

We consider $P(\hat a=0)$; the corresponding
result for $P(\hat b=0)$ follows by exchanging
$a$ and $b$.

\paragraph{Exact expression for fixed training features.}

According to the KKT conditions of
Appendix~\ref{app:solve_equations_Lasso},
setting $\hat a=0$ gives
\begin{equation}
 \hat b=\frac{S(w_2,L)}{q_y},
 \qquad
 |w_1-h\hat b|\le L,
 \label{eq:lasso2d_prob_kkt}
\end{equation}
where $S(w,L)=\operatorname{sgn}(w)(|w|-L)_+$
is the soft-thresholding function and
$\boldsymbol w=G\boldsymbol\beta+
\boldsymbol\xi$.

The projected noise is Gaussian with
covariance $\sigma_\eta^2G$.
For fixed $q_x,q_y,h$, we can write
\begin{equation}
 \xi_x=\frac{h}{q_y}\xi_y+\zeta,
 \qquad
 \zeta\sim\mathcal N
 \left(0,\sigma_\eta^2
 \left(q_x-\frac{h^2}{q_y}\right)\right),
 \label{eq:lasso2d_prob_noise}
\end{equation}
where $\zeta$ is independent of $\xi_y$.

Using $w_2=q_yb+ha+\xi_y$ and defining
\begin{equation}
 c(w)=w-S(w,L)
 =\begin{cases}
 -L,&w<-L,\\
 w,&|w|\le L,\\
 L,&w>L,
 \end{cases}
\end{equation}
the second KKT condition becomes
\begin{equation}
 \left|
 q_xa-\frac{h^2a}{q_y}
 +\frac{h}{q_y}c(w_2)+\zeta
 \right|\le L.
 \label{eq:lasso2d_prob_condition}
\end{equation}
This expression is exact for fixed $G$.

\paragraph{Quadratic-fluctuation approximation.}

We now use $G=Q\mathbf I+\Delta$
and expand the probability through
second order in the matrix fluctuations,
as in Section~\ref{sec:lasso2d}.

For $h=0$, the probability reduces to
the single-parameter result
\begin{equation}
 p_0(a,q,L)
 =\Phi(u_-)-\Phi(u_+),
 \qquad
 u_\pm=\frac{aq\mp L}{\sigma_\eta\sqrt q}.
 \label{eq:lasso2d_prob_single}
\end{equation}

The diagonal contribution to the expansion
is determined by the second derivative
$p_{0,qq}$. With
$\alpha=a\sqrt q/\sigma_\eta$ and
$t=L/(\sigma_\eta\sqrt q)$, it reads
\begin{equation}
\begin{aligned}
 p_{0,qq}(a,q,L)=\frac{1}{4q^2}
 \bigg\{&
 \phi(u_-)
 \left[-\alpha+3t
 -(\alpha+t)(\alpha-t)^2\right]\\
 &-\phi(u_+)
 \left[-\alpha-3t
 -(\alpha-t)(\alpha+t)^2\right]
 \bigg\}.
\end{aligned}
\label{eq:lasso2d_prob_qq}
\end{equation}

To express the off-diagonal correction,
we use the quantities $P_c,D_c$ and
$u_{c,\pm}$ defined in
Eq.~\eqref{eq:lasso2d_primitives_new}.
We additionally define
\begin{equation}
 B_b=\left\langle c(w_2)^2\right\rangle_{h=0},
 \label{eq:lasso2d_prob_B_def}
\end{equation}
where $w_2$ is Gaussian with mean
$\mu=Qb$ and variance $s^2=\sigma_\eta^2Q$.
Writing $\phi_\pm=\phi(u_{b,\pm})$,
we obtain
\begin{equation}
\begin{aligned}
 B_b={}&
 (\mu^2+s^2)(1-P_b)\\
 &+2\mu s(\phi_- -\phi_+)\\
 &+s^2(u_{b,+}\phi_+
       -u_{b,-}\phi_-)\\
 &+L^2P_b.
\end{aligned}
 \label{eq:lasso2d_prob_B}
\end{equation}

Expanding Eq.~\eqref{eq:lasso2d_prob_condition}
in $h$ and averaging over the independent
Gaussian variables gives the coefficient
\begin{equation}
\begin{aligned}
 H_{ab}={}&\frac{aP_bD_a}{Q}\\
 &+\frac{
 u_{a,+}\phi(u_{a,+})
 -u_{a,-}\phi(u_{a,-})
 }{2\sigma_\eta^2Q}
 \left(
 \frac{B_b}{Q^2}
 -\frac{\sigma_\eta^2}{Q}
 \right).
\end{aligned}
\label{eq:lasso2d_prob_H}
\end{equation}
The first term accounts for the shift
of the Lasso selection boundary,
whereas the second includes the
associated fluctuations and the
change in the conditional noise variance.

Using $\langle\delta q_x\rangle
=\langle h\rangle=0$, the final result is
\begin{equation}
{
\begin{aligned}
 P(\hat a=0)\simeq{}&
 p_0(a,Q,L)\\
 &+\frac{V_q}{2}p_{0,qq}(a,Q,L)
 +V_h H_{ab},
 \qquad L=M\lambda.
\end{aligned}}
\label{eq:lasso2d_prob_final}
\end{equation}
The analogous probability $P(\hat b=0)$
is obtained by exchanging $a$ and $b$.

For $L=0$, the probability vanishes,
whereas for $L\to\infty$ it approaches
one, as required.

In Fig.~6f, we evaluate
Eq.~\eqref{eq:lasso2d_prob_final}
at the optimal Lasso regularization
parameter determined in
Appendix~\ref{app:lasso2d_optimality},
choosing the coefficient with the
smaller absolute true value.

\section{Explicit determination of the optimal two-parameter Lasso regularization}
\label{app:lasso2d_optimality}

We provide the analytical derivatives
required to minimize the quadratic-fluctuation
test error in Eq.~\eqref{eq:lasso2d_fluct_new}.
Together with the expressions for
the test error, these results allow
the improvement to be calculated
without numerical differentiation
or averaging over training data.

Throughout this appendix, $Q$, $V_q$,
and $V_h$ are treated as given
statistical quantities. We use
\begin{equation}
 s=\sigma_\eta\sqrt Q,\qquad
 t=\frac{L}{s},\qquad
 \alpha_c=\frac{c\sqrt Q}{\sigma_\eta},
 \quad c\in\{a,b\}.
\end{equation}
The dimensionless thresholds are
$u_{c,\pm}=\alpha_c\mp t$.
For compactness, we write
\begin{equation}
 \phi_{c,\pm}=\phi(u_{c,\pm}).
\end{equation}

\paragraph{Derivatives of the one-dimensional quantities.}

The functions $P_c$, $D_c$, $R_c$, and $T_c$
are defined in Eq.~\eqref{eq:lasso2d_primitives_new}.
In particular, $R_c$ can be calculated from
\begin{equation}
 R_c=\frac{\sigma_\eta^2}{Q}f(\alpha_c,t),
\end{equation}
where the explicit function $f$ is given
in Eq.~\eqref{eq:fluct1d_lasso_f}.

Differentiating at fixed $Q$ gives
\begin{align}
 P_{c,L}
 &=-\frac{\phi_{c,+}+\phi_{c,-}}{s},\\
 D_{c,L}
 &=\frac{
 u_{c,+}\phi_{c,+}
 +u_{c,-}\phi_{c,-}}{s^2},\\
 R_{c,L}
 &=\frac{2}{Q^2}
 \left[
 LP_c-s(\phi_{c,+}+\phi_{c,-})
 \right],
 \label{eq:lasso2d_RL_new}\\
 T_{c,L}
 &=R_{c,L}+c^2P_{c,L}.
 \label{eq:lasso2d_derivatives_app}
\end{align}
Here, the subscript $L$ denotes
differentiation with respect to $L$.

The remaining diagonal contribution
requires $R_{qqL}$.
Differentiating the explicit curvature
in Eq.~\eqref{eq:R_qq_explicit}
with respect to $L$ at fixed $q=Q$
gives
\begin{equation}
\begin{aligned}
 R_{qqL}(c,Q,L)
 =\frac{\sigma_\eta^2}{Q^3s}
 \bigg[
 &12tP_c\\
 &+\frac{
 (\alpha_c^2-1)t^2
 -(\alpha_c^4+6\alpha_c^2+15)
 }{2}
 (\phi_{c,+}+\phi_{c,-})\\
 &+\frac{\alpha_ct}{2}
 (t^2-\alpha_c^2-9)
 (\phi_{c,+}-\phi_{c,-})
 \bigg].
\end{aligned}
\label{eq:lasso2d_RqqL_app}
\end{equation}
Thus, both the diagonal fluctuation
contribution and its derivative
are explicitly known.

\paragraph{Derivative of the coupling correction.}

The coupling function $\mathcal C_h$
is given in Eq.~\eqref{eq:lasso2d_coupling_new}.
Using the derivatives above, we obtain
\begin{equation}
\begin{aligned}
 \mathcal C_{h,L}
 ={}&
 \sum_{(c,d)\in\{(a,b),(b,a)\}}
 \bigg[
 P_{c,L}R_d+P_cR_{d,L}\\
 &\quad
 +2(T_{c,L}P_d+T_cP_{d,L})\\
 &\quad
 -Qc(D_{c,L}R_d+D_cR_{d,L})\\
 &\quad
 +2\sigma_\eta^2c
 (D_{c,L}P_d+D_cP_{d,L})
 \bigg]\\
 &-\frac{4\sigma_\eta^2}{Q}
 (P_{a,L}P_b+P_aP_{b,L}).
\end{aligned}
\label{eq:lasso2d_C_derivative_app}
\end{equation}

All quantities on the right-hand side
are given explicitly by
Eqs.~\eqref{eq:lasso2d_primitives_new},
\eqref{eq:lasso2d_derivatives_app},
and the single-parameter results
of Section~\ref{sec:fluctuation_1d}.

\paragraph{Optimal regularization parameter.}

We define the one-dimensional function
\begin{equation}
\begin{aligned}
 \mathcal S(L)={}&
 R_{a,L}+R_{b,L}\\
 &+\frac{V_q}{2}
 \left[
 R_{qqL}(a,Q,L)
 +R_{qqL}(b,Q,L)
 \right]\\
 &+\frac{V_h}{Q^2}
 \mathcal C_{h,L}(a,b,Q,L).
\end{aligned}
\label{eq:lasso2d_root_function_app}
\end{equation}

The stationary points of the quadratic
test-error approximation satisfy
\begin{equation}
 \mathcal S(L)=0,\qquad L\geq0.
 \label{eq:lasso2d_stationarity_new}
\end{equation}
This is an explicit scalar equation
involving only elementary functions
and the standard normal functions
$\phi$ and $\Phi$.

The optimal value $L_{\mathrm{opt}}$
is obtained by finding the nonnegative
stationary points and selecting the
one with the lowest test error.
The boundary cases $L=0$ and
$L\to\infty$ must also be considered.
The corresponding regularization
parameter is
\begin{equation}
 \lambda_{\mathrm{opt}}
 =\frac{L_{\mathrm{opt}}}{M}.
\end{equation}

\paragraph{Direct calculation of the improvement.}

At $L=0$, the quadratic approximation
reduces to the unregularized result
\begin{equation}
 E_{\mathrm{test}}^{\mathrm L}(0)
 \simeq\sigma_\eta^2+
 2\sigma_x^2\sigma_\eta^2
 \left[
 \frac1Q+\frac{V_q+V_h}{Q^3}
 \right].
 \label{eq:lasso2d_I0_app}
\end{equation}

Consequently, the improvement at the
optimal regularization parameter is
\begin{equation}
\begin{aligned}
 I_{\mathrm L}\simeq\sigma_x^2\bigg[
 &\frac{2\sigma_\eta^2}{Q}
 +\frac{2\sigma_\eta^2(V_q+V_h)}{Q^3}\\
 &-R_a-R_b\\
 &-\frac{V_q}{2}
 \left(
 R_{qq}(a,Q,L)+R_{qq}(b,Q,L)
 \right)\\
 &-\frac{V_h}{Q^2}
 \mathcal C_h(a,b,Q,L)
 \bigg]_{L=L_{\mathrm{opt}}}.
\end{aligned}
\label{eq:lasso2d_I_direct_app}
\end{equation}
The quantities $R_c$, $R_{qq}$, and
$\mathcal C_h$ are evaluated using
the explicit equations in the main text.

For completeness, the limiting test
error for $L\to\infty$ is
\begin{equation}
 E_{\mathrm{test}}^{\mathrm L}(\infty)
 =\sigma_\eta^2+\sigma_x^2(a^2+b^2).
\end{equation}

Equations~\eqref{eq:lasso2d_root_function_app}
and \eqref{eq:lasso2d_I_direct_app}
provide a direct procedure for
calculating the optimal Lasso
regularization and the corresponding
improvement for arbitrary true
parameters $a$ and $b$.

The results are exact evaluations
of the quadratic fluctuation
approximation, but not of the
full finite-training-set average
in Eq.~\eqref{eq:lasso2d_exact_risk_new}.

\section{Finite-training-set corrections in the mixed-parameter regime}
\label{app:eps_eff_calculation}

We consider the limiting case $a\to\infty$ and $b=0$,
for which Lasso outperforms Ridge regularization.
As shown in Section~\ref{sec:comparison_2d},
the leading approximation $G=Q\mathbf I$
gives a finite Lasso improvement.
Here, we determine the corrections arising from
fluctuations of the training-feature matrix.

For $G=Q\mathbf I$, the dimensionless Lasso
test error in this limit is
\begin{equation}
 F(t)=1+t^2+g(t),
 \qquad
 g(t)=2\left[(1+t^2)\Phi(-t)-t\phi(t)\right],
\end{equation}
where $t=L/(\sigma_\eta\sqrt Q)$.
The optimal threshold $t_0$ satisfies
\begin{equation}
 t_0[1+2\Phi(-t_0)]=2\phi(t_0),
 \qquad t_0\simeq0.436.
\end{equation}
Using this relation, the improvement becomes
\begin{equation}
 \begin{aligned}
 \frac{I_{\mathrm L}}{K}
 &=2-F(t_0)\\
 &=1-2\Phi(-t_0)
 \simeq0.337,
 \end{aligned}
\end{equation}
with $K=\sigma_x^2\sigma_\eta^2/Q$.
The expression $1-2\Phi(-t_0)$ also equals
the probability of suppressing the vanishing
coefficient, as stated in
Eq.~\eqref{eq:lasso2d_selection_improvement}.

We now include the quadratic fluctuations
of the Gram matrix. Inserting the limiting
parameters into Eq.~\eqref{eq:lasso2d_fluct_new}
gives
\begin{equation}
 \frac{E_{\mathrm{test}}^{\mathrm L}-\sigma_\eta^2}{K}
 \simeq F(t)
 +\frac{V_q}{Q^2}A(t)
 +\frac{V_h}{Q^2}C(t),
 \label{eq:lasso2d_mixed_finiteM_app}
\end{equation}
where
\begin{equation}
\begin{aligned}
 A(t)&=1+3t^2+(2+6t^2)\Phi(-t)
       -\frac{11}{2}t\phi(t),\\
 C(t)&=(4+12t^2)\Phi(-t)-6t\phi(t).
\end{aligned}
\label{eq:lasso2d_mixed_AC_app}
\end{equation}
The functions $A(t)$ and $C(t)$ describe
the contributions from diagonal and
off-diagonal fluctuations, respectively.

At $t=0$, all three functions equal two.
Consequently, the unregularized test error is
\begin{equation}
 \frac{E_{\mathrm{test}}(0)-\sigma_\eta^2}{K}
 \simeq 2+2\frac{V_q+V_h}{Q^2}.
\end{equation}

Since $F'(t_0)=0$, the fluctuation-induced shift
of the optimal threshold contributes to the
minimum test error only at second order in
the fluctuation variances. To first order,
the improvement is therefore
\begin{equation}
 \begin{aligned}
 \frac{I_{\mathrm L}}{K}\simeq{}&
 [F(0)-F(t_0)]\\
 &+\frac{V_q}{Q^2}[A(0)-A(t_0)]\\
 &+\frac{V_h}{Q^2}[C(0)-C(t_0)]\\
 \simeq{}&
 0.337+0.258\frac{V_q}{Q^2}
       +0.868\frac{V_h}{Q^2}.
 \end{aligned}
 \label{eq:lasso2d_mixed_improvement_finiteM_app}
\end{equation}
Both corrections are positive. For equal
fluctuation variances, the contribution
from the off-diagonal coupling is
substantially larger.

For Latin hypercube sampling (LHS), the
variances derived in
Appendix~\ref{app:ridge2d_sampling} give
\begin{equation}
 \frac{V_q}{Q^2}
 =\frac4{M^3}-\frac{16}{5M^5},
 \qquad
 \frac{V_h}{Q^2}
 =\frac1M+\frac{(M-1)(M+1)^2}{M^5}.
\end{equation}
Thus, within the quadratic-fluctuation
approximation, the leading finite-$M$
correction is
\begin{equation}
 \frac{I_{\mathrm L}}{K}
 \simeq 0.337+\frac{0.868}{M}
 +O(M^{-2}).
 \label{eq:lasso2d_mixed_LHS_M_app}
\end{equation}

Hence, the leading correction arises from
the off-diagonal fluctuations, whereas
the diagonal contribution is strongly
suppressed by LHS. The stated expansion
in $1/M$ refers to the quadratic-fluctuation
approximation; higher-order fluctuations
of the Gram matrix are not included.

\section{Small-parameter limit for two-parameter Lasso regularization}
\label{app:lasso2d_small_small}

We consider the limit in which both true
parameters approach zero, using the
zeroth-order approximation $G=Q\mathbf I$.
As in Section~\ref{sec:comparison_2d},
we introduce
$\alpha=|a|\sqrt Q/\sigma_\eta$,
$\beta=|b|\sqrt Q/\sigma_\eta$, and
$t=L/(\sigma_\eta\sqrt Q)$.
The dimensionless Lasso test error,
excluding the irreducible noise contribution,
is $f(\alpha,t)+f(\beta,t)$, where $f$
is defined in Eq.~\eqref{eq:fluct1d_lasso_f}.
For the zero estimator, the corresponding
error is $\alpha^2+\beta^2$.

For a single coefficient with dimensionless
true value $\gamma\geq0$, differentiation gives
\begin{equation}
 \frac12\frac{\partial f(\gamma,t)}{\partial t}
 =t\left[\Phi(\gamma-t)+\Phi(-\gamma-t)\right]
 -\phi(\gamma-t)-\phi(\gamma+t).
 \label{eq:lasso2d_small_derivative_app}
\end{equation}
For $\gamma=0$, this derivative is negative
for all finite $t\geq0$, so that the minimum
is reached as $t\to\infty$.

For small but nonzero parameters, we define
$\delta=\max(\alpha,\beta)$.
The optimal threshold becomes large as
$\delta\to0$. Using the Gaussian-tail expansion
\begin{equation}
 \Phi(-z)=\phi(z)
 \left[\frac1z-\frac1{z^3}+O(z^{-5})\right],
 \qquad z\to\infty,
\end{equation}
in Eq.~\eqref{eq:lasso2d_small_derivative_app}
shows that the balance between the leading
terms is governed by the products
$t\alpha$ and $t\beta$.
For fixed ratios between the two small
parameters, this gives
\begin{equation}
 t_{\mathrm{opt}}=O(\delta^{-1}).
\end{equation}

Consequently, the probability of retaining
a nonzero estimate is governed by Gaussian
tails with arguments of order $1/\delta$.
The reduction of the optimized test error
below the zero-estimator error is therefore
exponentially small in $1/\delta^2$,
apart from algebraic prefactors:
\begin{equation}
 \begin{aligned}
 E_{\mathrm{test,opt}}^{\mathrm L}
 &=\sigma_\eta^2+\sigma_x^2(a^2+b^2)
   -\delta E_{\mathrm L},\\
 \delta E_{\mathrm L}
 &=O\left(e^{-c/\delta^2}\right),
 \qquad c>0.
 \end{aligned}
 \label{eq:lasso2d_small_bound_app}
\end{equation}
The constant $c$ depends on the relative
magnitudes of $\alpha$ and $\beta$.
Its value is not needed for the comparison
with Ridge regularization: the corresponding
improvement contains an algebraic correction
of order $(\alpha^2+\beta^2)^2$, which dominates
the exponentially small Lasso correction
for sufficiently small parameters.
\clearpage
\section{Impact of $M$ on the accuracy of the fluctuation approximation in Ridge regularization}

\begin{figure}[h!]
    \centering
    \includegraphics[width=\textwidth]{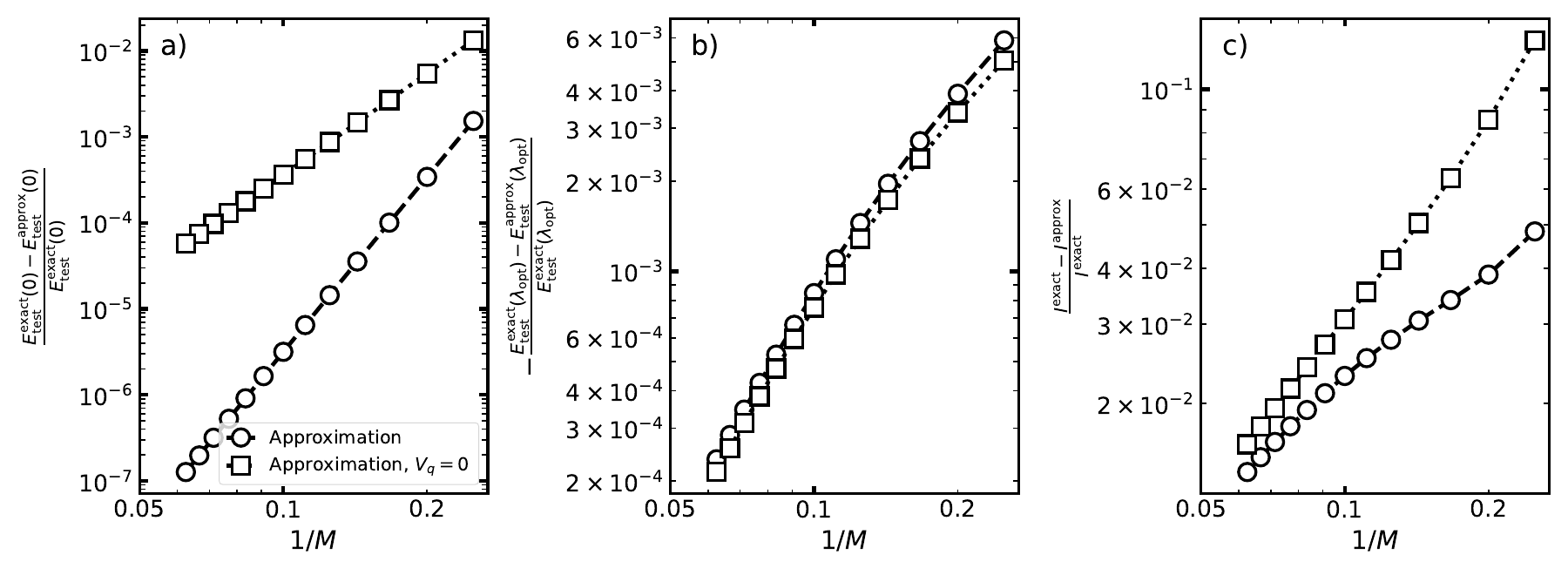}
    \caption{Relative deviation of a) $E_\mathrm{test}(0)$, b) $E_\mathrm{test}(\lambda_\mathrm{opt})$ and c) improvement $I$ between the exact theory and the fluctuation approximation for varying $M$ in the one-parameter Ridge regularization for $b=0.7$.}
    \label{fig:app_figure_7}
\end{figure}

\begin{figure}[h!]
    \centering
    \includegraphics[width=\textwidth]{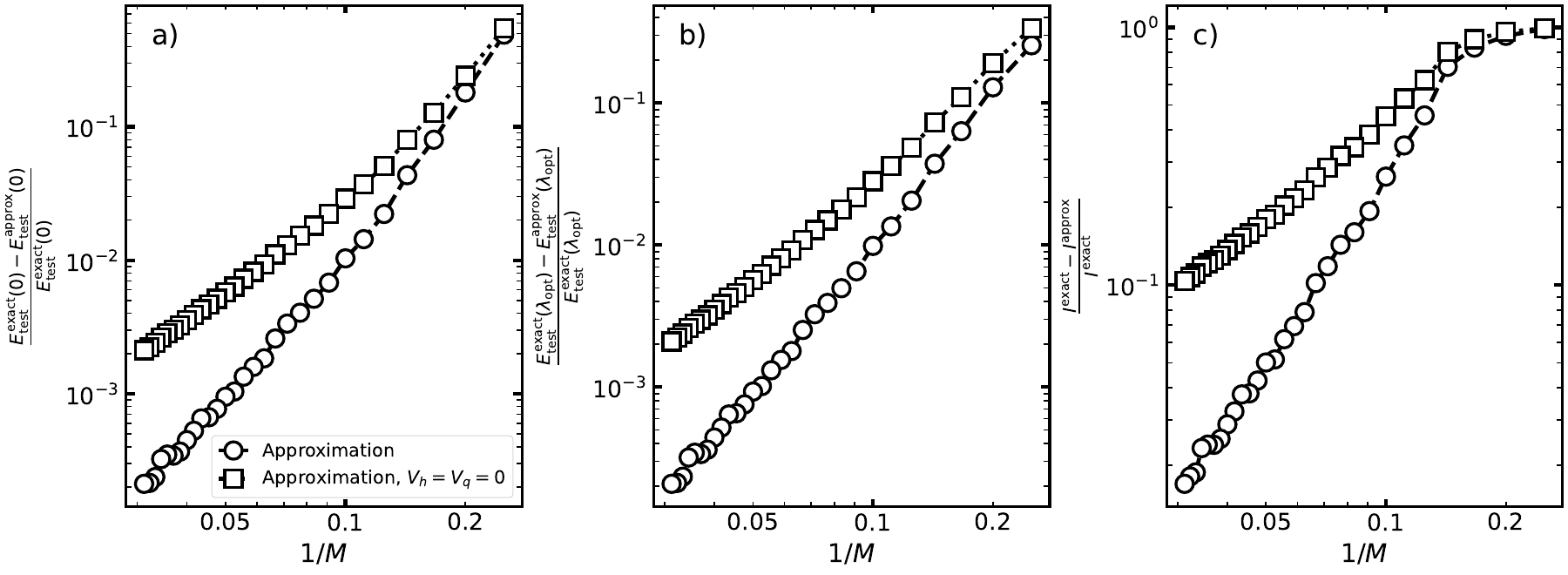}
    \caption{Relative deviation of a) $E_\mathrm{test}(0)$, b) $E_\mathrm{test}(\lambda_\mathrm{opt})$ and c) improvement $I$ between the exact theory and the fluctuation approximation for varying $M$ in the two-parameter Ridge regularization for $a=0.1$ and $b=10$.}
    \label{fig:app_figure_8}
\end{figure}

\clearpage
\section{Effect of different model parameters for the single-parameter model}
\label{app:parameter_variation}

\begin{figure}[h!]
    
    \includegraphics[width=\linewidth]{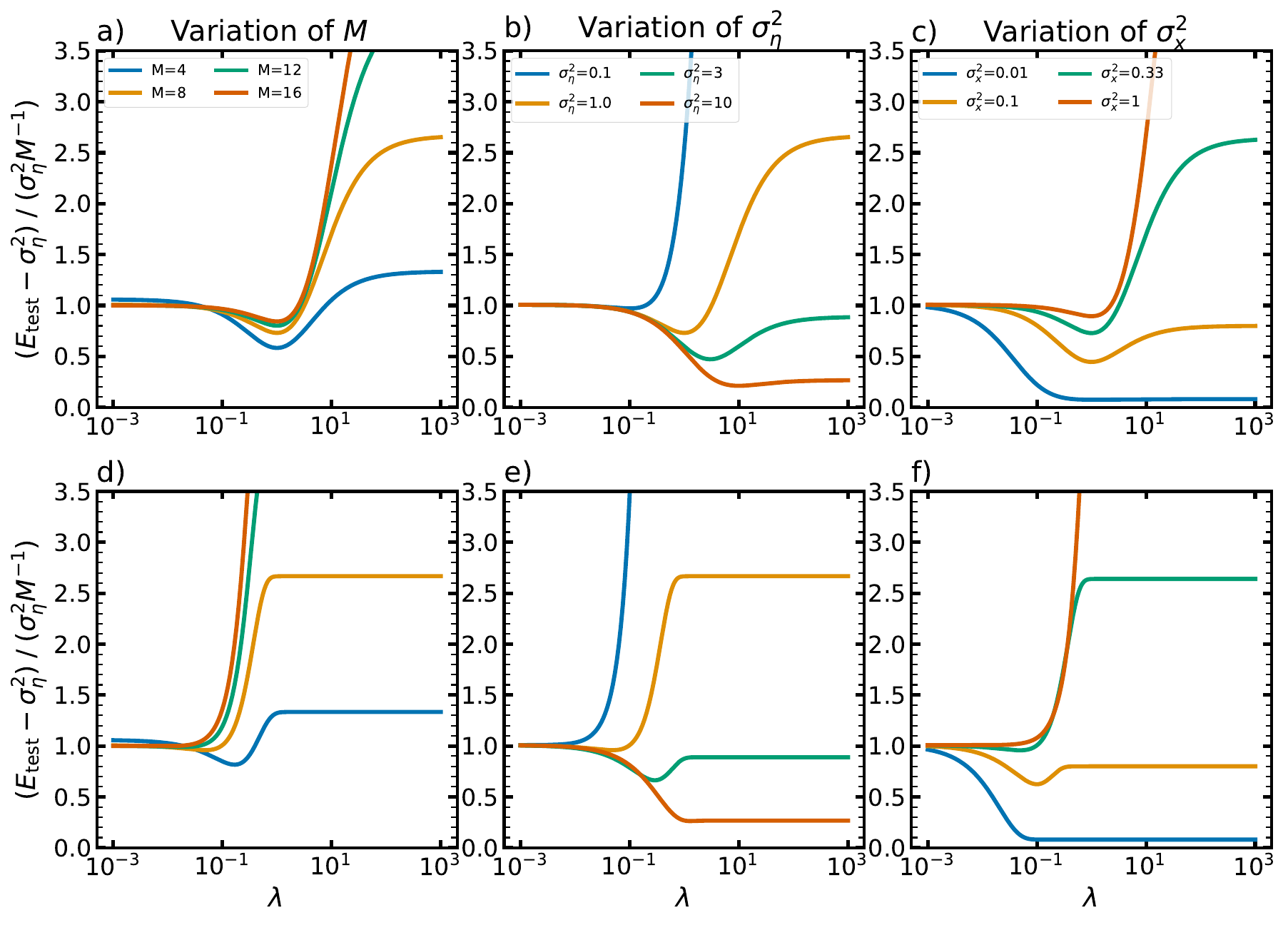}
    \caption{Effect of varying $M$ (a,d), $\sigma_\eta^2$ (b,e) and $\sigma_x^2$ (c,f) in Ridge (top row) and Lasso (bottom row) regularization. The other parameters are kept constant: $b=0.7$, $\sigma_\eta^2=1$, $\sigma_x^2=\frac{1}{3}$ and $M=8$.}
    \label{fig:app_figure_9}
\end{figure}

In the following, we discuss the dependence of the normalized test error
\begin{equation}
    \epsilon(\lambda)= \frac{E_\mathrm{test}(\lambda) - \sigma_\eta^2}{ \sigma_\eta^2 M^{-1}}
\end{equation}
on the sample size $M$, noise variance $\sigma_\eta^2$ and feature variance $\sigma_x^2$. 
Neglecting fluctuations in the feature variance gives $\epsilon(0)=1$.
In the limit of strong regularization, the fitted coefficient vanishes and hence
\begin{equation}
    \lim_{\lambda\to\infty}\epsilon(\lambda)
    = v,
    \qquad
    v=\frac{Mb^2\sigma_x^2}{\sigma_\eta^2}.
\end{equation}
Unlike the small $\lambda$-limit, the large $\lambda$ limit is independent of small feature fluctuations.

First, we vary $M$ in \cref{fig:app_figure_9}a and d, while keeping $b=1$, $\sigma_\eta=1$ and $\sigma_x^2=\frac{1}{3}$ fixed. Increasing $M$ increases $v$ and therefore raises the large-$\lambda$ plateau.
The depth of the minimum relative to the lower endpoint decreases with increasing $M$, when $v\ge1$; and for $v<1$, it instead increases until $v=1$. Furthermore, in Lasso regularization a shift of the minimum toward smaller values of $\lambda$ is observed. 
The deviation of the $M=4$ curve from $\epsilon(0) \simeq 1$ reflects the finite-sample feature fluctuations, which become more dominant with decreasing $M$. 

Next, we vary $\sigma_\eta^2$ at fixed $M=8$ in \cref{fig:app_figure_9}b and e. Increasing the noise variance decreases $v$. The minima is most pronounced at the intermediate noise variances $\sigma_\eta^2=1$ and $\sigma_\eta^2=3$ for which $v$ is closest to one.  
Similarly, increasing $\sigma_x^2$ increases $v$, as illustrated in \cref{fig:app_figure_9} c and f.

For Ridge regularization, the depth of the minimum $\Delta_{\mathrm{min}}$ can analyzed quantitatively when neglecting feature fluctuations. 
Differentiating $\epsilon(\lambda)$ yields the minimum of this quantity. Now, we define $\Delta_{\mathrm{min}}$ relative to the lower of the two endpoint errors:
\begin{equation}
\Delta_{\mathrm{min}}
=\min(1,v)-\epsilon_\mathrm{min}
=\min(1,v)-\frac{v}{1+v}
=
\begin{cases}
\dfrac{v^2}{1+v}, & v\le1,\\
\dfrac{1}{1+v}, & v\ge1.
\end{cases}
\end{equation}
The dip becomes shallow for both $v\ll1$ and $v\gg1$. The maximum depth is 0.5 and occurs for $v=1$, where the two endpoint errors are equal. 
Lasso has the same limiting endpoint values, however a separate calculation for $\Delta_{\mathrm{min}}$ would be necessary. For simplicity, we restrain therefore to the numerical evaluation of $\Delta_{\mathrm{min}}$ for Lasso regularization.
\end{document}